\documentclass[11pt]{amsart}
\usepackage[utf8]{inputenc}
\usepackage{amsmath,amssymb,amscd}
\usepackage[nospace,noadjust]{cite}
\usepackage{relsize}
\usepackage[dvipsnames]{xcolor}
\usepackage{marginfix}
\usepackage{cancel,marginnote}
\usepackage{tikz}
\usepackage{tikz-cd}
\usetikzlibrary{arrows.meta,positioning,calc,decorations.markings}
\usepackage{colortbl}
\usepackage{xcolor}

\usepackage{array,tabularx}

\usepackage[margin=2.5cm]{geometry}
\usepackage{comment}
\usepackage{mdframed}
\usepackage{url}
\usepackage{enumitem}
\usepackage{hyperref}
\usepackage{cleveref}

\setlist[enumerate,1]{label=\textup{(\roman*)}}
\hypersetup{
    colorlinks = true,
    urlcolor   = blue,
    linkcolor  = Purple,
    citecolor  = red,
    pdftitle   = {Hughes-Kleinfeld-type MRD codes in any characteristic}
}

\newcommand{\C}{\mathcal{C}}

\newtheorem{theorem}{Theorem}[section]

\newtheorem{lemma}[theorem]{Lemma}

\newtheorem{corollary}[theorem]{Corollary}
\newtheorem{definition}[theorem]{Definition}
\newtheorem{proposition}[theorem]{Proposition}

\newtheorem{remark}[theorem]{Remark}

\newcommand{\fqn}{\mathbb{F}_{q^n}}

\newcommand{\cN}{{\mathcal N}}

\newcommand{\cL}{{\mathcal L}}

\newcommand{\F}{{\mathbb F}}

\newcommand{\Tr}{{\mathrm{Tr}}}

\newcommand{\K}{{\mathbb K}}
\newcommand{\fq}{{\mathbb F}_{q}}

\newcommand{\N}{\mathrm{N}}

\newcommand{\rk}{\mathrm{rk}}

\newcommand{\HH}{\mathcal{H}}

\newcommand{\Gal}{\mathrm{Gal}}
\newcommand{\GL}{\mathrm{GL}}
\newcommand{\End}{\mathrm{End}}
\newcommand{\Aut}{\mathrm{Aut}}
\newcommand{\LL}{\mathbb{L}}

\newcommand{\id}{\mathrm{id}}

\newcommand{\gcrd}{\mathrm{gcrd}}
\newcommand{\lclm}{\mathrm{lclm}}

\newcommand{\MF}{\mathcal{M}_{F}}
\newcommand{\Fix}{\mathrm{Fix}}

\newcommand{\Cen}{\mathrm{Cen}}

\newcommand{\EF}{{\mathbb E}_F}
\newcommand{\A}{{\mathbb A}}

\newcommand{\lid}{\mathcal{I}_{\ell}}
\newcommand{\rid}{\mathcal{I}_{r}}

\newcommand{\tr}{\mathrm{tr}}

\title[Hughes-Kleinfeld-Type MRD Codes in any Characteristic]
{Hughes-Kleinfeld-Type MRD Codes in any Characteristic}
\date{}
\author[G. Longobardi]{Giovanni Longobardi}
\address{Giovanni Longobardi, \textnormal{University of Naples Federico II, Naples, Italy}}
\email{giovanni.longobardi@unina.it}
\author[G. Marino]{Giuseppe Marino}
\address{Giuseppe Marino, \textnormal{University of Naples Federico II, Naples, Italy}}
\email{giuseppe.marino@unina.it}
\author[P. Santonastaso]{Paolo Santonastaso}
\address{Paolo Santonastaso, \textnormal{University of Naples Federico II, Naples, Italy}}
\email{paolo.santonastaso@unina.it}
\author[A. Vinçotte]{Adrien Vinçotte}
\address{Adrien Vinçotte, \textnormal{Universit\'e de Rennes, IRMAR, Rennes, France}}
\email{adrien.vincotte@univ-rennes.fr}
\begin{document}

\begin{abstract}
A classical construction of semifields is due to Hughes and
Kleinfeld [D.~R.~Hughes and E.~Kleinfeld,
\emph{Seminuclear extensions of Galois fields},
Amer. J. Math. \textbf{82} (1960), no.~3, 389--392],
who described all proper semifields which are quadratic
extensions of a finite field contained in both their middle
and right nuclei.
In this paper, we extend a subfamily of these semifields
using quotients of skew polynomial rings. Our construction
yields infinitely many new semifields and additive maximum
rank-distance (MRD) codes in every characteristic. In particular, this construction lifts
the classical quadratic setting to semifields of dimension
greater than two over each of their nuclei.

More generally, the construction yields MRD codes of odd matrix
size with every nontrivial minimum distance,
allowing odd and even characteristics.
We determine the nuclei and centres of the semifields and
the corresponding code invariants, and prove that the code
family is closed, up to equivalence, under adjoints and
Delsarte duality. We establish novelty of our family for explicit infinite
ranges of parameters by combining nuclear invariants with
the dimension of a linear span.
\end{abstract}

	\maketitle

\section{Introduction}
A semifield is a division algebra with identity whose multiplication
is not required to be associative. The octonions, discovered by Graves in 1843, provide a classical example of a nonassociative division algebra over the real numbers. In this paper, we consider finite semifields. Wedderburn's theorem asserts that every finite associative
semifield is a field. In contrast, finite nonassociative
semifields do exist: the first examples were constructed
by Dickson in 1906 \cite{dickson1906commutative}.
The topic was subsequently developed by Albert, who constructed
the generalized twisted fields and investigated the connection
between semifields and projective planes
\cite{albert1942non,albert1961generalized}, and by Knuth, who
obtained further constructions and studied semifields and
isotopy through their representation by nonsingular cubical
arrays \cite{knuth1965finite}. We therefore focus on proper semifields, that is, semifields whose
multiplication is not associative. To every semifield one associates three substructures,
called its left, middle and right nuclei. Each is a subfield
consisting precisely of those elements for which the associative
law holds in the corresponding position, for every choice of the
remaining two elements.
A notable construction of semifields was given by Hughes and
Kleinfeld \cite{hughes1960seminuclear} in 1960. They described all
proper semifields which are quadratic extensions of a finite
field $\F$ contained in both their middle and right nuclei. They showed that, after
a suitable choice of basis, the multiplication is determined
by a nonidentity automorphism $\tau$ of $\F$ and two scalars
$\delta_0,\delta_1\in \F$. The division property is equivalent
to the condition that
\[
w\tau(w)+\delta_1w-\delta_0=0
\]
has no solution in $\F$. They also proved that every nonprime
finite field admits such a nonassociative extension. Thus their
work gives both a description of all semifields satisfying these
nuclear conditions and an existence result in every characteristic.

Another classical approach to semifield constructions comes
from skew polynomial rings. The theory developed by Ore
\cite{ore1933theory} and Jacobson \cite{jacobson2009finite}
underlies Petit's construction from irreducible skew polynomials
\cite{petit1966certains}. This construction was later rediscovered
by Jha and Johnson \cite{Jha1989analog} using semilinear
transformations. The resulting semifields are usually called
cyclic semifields. Other approaches to semifield constructions exploit geometric
structures, such as symplectic spreads
\cite{kantor_commutative_2003}, or polynomial descriptions,
such as planar Dembowski--Ostrom polynomials in odd characteristic
\cite{coulter2008commutative,zhou2013twoparameter}.
Using biprojective polynomial representations, G\"olo\u{g}lu and
K\"olsch \cite{gologlu2023exponential} constructed a family of
commutative semifields and developed group-theoretic methods
for determining isotopy. These methods yielded lower bounds
exponential in the extension degree for the number of isotopy
classes in their family. These developments also contribute to the broader goal of
enumerating semifields up to isotopy. Kantor \cite{kantor2006finite}
conjectured that the number of isotopy classes of semifields
of order $N$ is not bounded above by any polynomial in $N$.
Such growth has been established in characteristic two
\cite{kantor2004symplectic},
whereas the odd-order case remains open. We refer to \cite{lavrauw2011finite,kantor2006finite,sheekeysurvey}
for surveys of finite semifield constructions and their connections
with finite geometry.

Semifields also occur as a special case of maximum rank-distance
\emph{(MRD)} codes. A rank-metric code is a set of matrices of fixed dimensions
over a finite field, equipped with the rank distance.
The rank distance between two matrices is the rank of their
difference. Codes attaining the corresponding Singleton-like
bound \cite{delsarte1978bilinear} are called maximum rank-distance (MRD) codes.
The left multiplication maps of a semifield form an additive
MRD code in which every nonzero matrix is invertible. Conversely,
every additive MRD code in a space of square matrices with full
minimum distance is equivalent to a semifield spread set.
This correspondence places semifield constructions within the
more general problem of constructing MRD codes for arbitrary
minimum distance. Delsarte \cite{delsarte1978bilinear}, and independently Gabidulin
\cite{gabidulin1985theory}, established the existence of linear
MRD codes over every finite field and for all admissible matrix
dimensions and minimum distances. These codes are commonly
known as Gabidulin codes. Sheekey \cite{sheekey2016new} introduced
the twisted Gabidulin codes, which contain Gabidulin codes as
special cases and also contain codes inequivalent to them. When every nonzero codeword is invertible, the construction yields generalized twisted fields. The generalized twisted Gabidulin family was
subsequently studied by Lunardon, Trombetti and Zhou
\cite{lunardon2018generalized}, who determined its equivalence
classes, adjoints and Delsarte duals, and showed that it properly
contains both the generalized Gabidulin and twisted Gabidulin
families up to equivalence.

A different construction was obtained by Trombetti and Zhou
\cite{trombetti2018new}. For odd $q$ and even $n\geq4$, their
family consists of $\F_q$-linear MRD codes in $M_n(\F_q)$
with every minimum distance $2\leq d\leq n$.
The full-distance case corresponds to Hughes--Kleinfeld
semifields, thereby extending this classical semifield
construction to MRD codes with arbitrary nontrivial minimum
distance.

In \cite{sheekey2020new}, Sheekey developed a construction
using quotients of skew polynomial rings. This framework
encompasses the generalized twisted Gabidulin codes and
contains both generalized twisted fields and cyclic semifields
as full-distance special cases, together with new semifields
and MRD codes. Recent work has established further structural properties of these
codes \cite{gomez2025adjoint,santonastaso2026autotopism}. Also, this quotient framework has been further investigated over
infinite fields
\cite{thompson2023division,lobillo2025quotients}, for iterative constructions of semifields \cite{kolsch2026iterative}, and for suitable square-free reducible polynomials in connection with sum-rank-metric codes
\cite{Martinez2018skew,neri2021twisted,neriSantonastaso2026skew}. In
\cite{lobillo2025quotients}, the skew polynomial
approach has been further developed and a second construction extending the
Trombetti--Zhou codes and Hughes--Kleinfeld semifields has been introduced.
Over finite fields, this family gives $\F_q$-linear MRD codes
in $M_n(\F_{q^s})$ for every $1\leq k<n$, with minimum distance
$n-k+1$. Its defining norm condition requires an element of
$\F_q$ to be a nonsquare, and the construction assumes that
$n$ is even. Thus, although both quotient constructions allow
the minimum distance to vary, the Hughes--Kleinfeld extension
in \cite{lobillo2025quotients} remains restricted to odd
characteristic and even matrix size.

\medskip
\noindent\textbf{Our contribution.}
We construct a family extending a subfamily of the
Hughes--Kleinfeld semifields and producing new semifields
and additive MRD codes in every characteristic.
More precisely, for every prime power $q_0$, odd
integer $n\geq3$, $s\geq1$, and every $1\leq k<n$,
\Cref{th:HK-MRD} gives an $\F_{q_0}$-linear MRD code
$\HH_k(\gamma,F)$ in $M_n(\F_{q_0^{2s}})$ with
\[
|\HH_k(\gamma,F)|=q_0^{2nsk},
\qquad
d\bigl(\HH_k(\gamma,F)\bigr)=n-k+1.
\]
Consequently, the construction provides the full range
$2\leq d\leq n$ of nontrivial minimum distances in odd
matrix dimension, including in characteristic two.

The construction uses a different configuration of subfields
from that underlying the Trombetti--Zhou codes.
Put $q=q_0^2$, $\LL=\F_{q^n}$ and
$\LL'=\F_{q_0^n}$. The two extreme coefficients of a skew
polynomial are restricted to $\LL'$ and $\gamma\LL'$,
respectively. Since $n$ is odd, the index-two subfield
$\LL'$ satisfies
\[
\LL'\cap\F_q=\F_{q_0},
\]
and hence does not contain the fixed field $\F_q$ of the
defining automorphism. For a monic irreducible polynomial
$F(Y)\in\F_q[Y]$ of degree $s$, with $F(Y)\neq Y$, this
leads to the sufficient MRD condition
\[
F(0)^k\N_{\LL/\F_q}(\gamma)\notin\F_{q_0}.
\]
Surjectivity of the norm ensures that admissible parameters
$\gamma$ exist for every fixed $F$ and $k$.
This condition applies uniformly in odd and even characteristic.

For $k=1$, we obtain semifields of order $q_0^{2ns}$ and
give their multiplication explicitly in
\Cref{th:HK-explicit-semifield}.
When $F(Y)=Y-1$, the construction recovers the
opposite Hughes--Kleinfeld semifields described in Proposition \ref{prop:HK-field-realization}.
Whereas, for $s\geq2$, \Cref{cor:HK-semifield-nuclei} determines
the left, middle and right nuclei and center.
The dimensions over the three nuclei are
$2s$, $2s$ and $n$, respectively.
In particular, the construction extends the
Hughes--Kleinfeld starting point to semifields having
dimension greater than two over each of their nuclei in any characteristic.

We determine the idealisers and the remaining nuclear
parameters of the codes in
\Cref{prop:HK-idealisers} and \Cref{th:HK-parameters}.
We also obtain explicit descriptions of their adjoints
and Delsarte duals, proving that the family is closed
under both operations up to equivalence;
see \Cref{th:HK-adjoint-dual} and \Cref{cor:HK-adjoint-dual-MRD}.

To establish the novelty of our construction, we combine a comparison of nuclear parameters with an analysis of the semifield structure. Indeed, our semifields have the same order,
centre and nucleus orders as suitable cyclic semifields.
We distinguish their spread sets using the dimension of
their $\F_{q_0^2}$-linear span, which is invariant under
code equivalence and transposition
(\Cref{lem:HK-quadratic-span}). Combining this invariant with the nuclear parameters,
\Cref{th:HK-newness} establishes new MRD codes for
\[
n\geq5\text{ odd},\qquad
s\geq1,\qquad
2\leq k\leq n-2,\qquad
n\nmid sk.
\]
The comparison includes the families in
Table~\ref{tab:HK-comparison}, their adjoints and
Delsarte duals. In the semifield case,
\Cref{prop:HK-semifield-newness} proves that, for
$s\geq2$ and $n\nmid s$, the resulting semifields are
not isotopic to the other families in
Table~\ref{tab:HK-semifield-comparison}, or to any member
of their Knuth orbits.

Finally, we describe the specialization $F(Y)=Y-1$
in terms of linearised polynomials.
This formulation relates the construction to the polynomial
representations commonly used in rank-metric coding theory,
where evaluation, composition and root-space dimensions
provide explicit descriptions of codewords, endomorphisms
and ranks.

\section{Preliminaries}	

In this section, we recall the basic notions concerning semifields and rank-metric codes, and describe matrix spaces through quotients of skew polynomial rings.

\subsection{Semifields and rank-metric codes}
\label{ssec:divalg}

Let $\F$ be a finite field. Throughout, an $\F$-algebra
$(\A,+,\star)$ is a finite-dimensional $\F$-vector space $\A$
equipped with an $\F$-bilinear multiplication
\[
\star:\A\times\A\longrightarrow\A,
\qquad (a,b)\longmapsto a\star b,
\]
which need not be associative. The algebra is \textbf{unital} if
there exists $1_{\A}\in\A$ such that
$1_{\A}\star a=a\star1_{\A}=a$ for every $a\in\A$. For $a\in\A$, let $L_a,R_a\in\End_{\F}(\A)$ denote left and
right multiplication by $a$, respectively:
\[
L_a(b)=a\star b,
\qquad
R_a(b)=b\star a.
\]
We call $\A$ a \textbf{division algebra} if $L_a$ and $R_a$ are
invertible for every $a\neq0$. Since $\A$ is finite-dimensional
over $\F$, this is equivalent to the absence of zero divisors.
A finite division algebra is called a \textbf{presemifield}; a
unital presemifield is called a \textbf{semifield}. Two presemifields $(\A,+,\star)$ and
$(\A',+',\star')$ are \textbf{isotopic} if there exist additive
bijections $h_1,h_2,h_3:\A\longrightarrow\A'$ such that
\[
h_1(a\star b)=h_2(a)\star'h_3(b)
\qquad\text{for all }a,b\in\A.
\]
The notion of isotopy of semifields has been introduced by Albert
\cite{albert1942non}, and it does not in general preserve the existence
of an identity or commutativity. It is well-known that every finite presemifield is
isotopic to a semifield.

For a semifield $\A$, its \textbf{left}, \textbf{middle}, and
\textbf{right nuclei} are, respectively,
\begin{align*}
\cN_{\ell}(\A)
&=\{u\in\A:
u\star(v\star w)=(u\star v)\star w,
\text{ for all }v,w\in\A\},\\
\cN_m(\A)
&=\{u\in\A:
v\star(u\star w)=(v\star u)\star w,
\text{ for all }v,w\in\A\},\\
\cN_r(\A)
&=\{u\in\A:
v\star(w\star u)=(v\star w)\star u,
\text{ for all }v,w\in\A\}.
\end{align*}
The \textbf{nucleus} is
\[
\cN(\A)
=\cN_{\ell}(\A)\cap\cN_m(\A)\cap\cN_r(\A),
\]
and the \textbf{centre} is
\[
Z(\A)
=\{u\in\cN(\A):
u\star a=a\star u\text{ for all }a\in\A\}.
\]
The nuclei and the centre of a finite semifield
are finite fields. Finite semifields define optimal rank-metric codes.

Let $\F$ be a finite field of characteristic $p$, and let $m,n$
be positive integers. The \textbf{rank distance} on
$M_{m\times n}(\F)$ is defined by
\[
d_{\rk}(A,B)=\rk(A-B),
\qquad A,B\in M_{m\times n}(\F).
\]
A \textbf{rank-metric code} is a subset
$\C\subseteq M_{m\times n}(\F)$. If $\lvert \C \rvert \geq 2$, its minimum distance is
\[
d(\C)=
\min_{\substack{A,B\in\C\\ A\neq B}}
\rk(A-B).
\]
We say that $\C$ is \textbf{additive} if it is closed under addition,
or equivalently, if it is an $\F_p$-vector subspace.
More generally, if $\F'$ is a subfield of $\F$, then
$\C$ is said to be \textbf{$\F'$-linear} whenever it is an
$\F'$-vector subspace of $M_{m\times n}(\F)$. An upper bound on the cardinality of a rank-metric code is
provided by the \emph{Singleton-like bound} \cite{delsarte1978bilinear}:
\begin{equation}\label{eq:singleton_rank}
|\C|\leq |\F|^{\max\{m,n\}(\min\{m,n\}-d+1)},
\end{equation}
where $d=d(\C)$. A code attaining equality in
\eqref{eq:singleton_rank} is called a \textbf{maximum rank distance
(MRD) code}. Two additive codes $\C_1,\C_2\subseteq
M_{m\times n}(\F)$ are said to be
\textbf{equivalent} if there exist
$U\in\GL_m(\F)$, $V\in\GL_n(\F)$, and
$\rho\in\Aut(\F)$ such that
\[
\C_2=U\C_1^\rho V
=\{UA^\rho V:A\in\C_1\},
\]
where $\rho$ acts entrywise on matrices. These transformations preserve
the rank distance and hence the MRD property. 

We now describe the correspondence between semifields and additive
MRD codes of full minimum distance; see e.g.
\cite{de2015algebraic,sheekey2020new}.
Let $\A$ be a semifield, and let $\F$ be any subfield of
$\cN_r(\A)$. Then $\A$ is a right vector space over $\F$,
with scalar multiplication induced by its multiplication.
Moreover, the left multiplication maps  are $\F$-linear, since
\[
L_a(b\star u)
=a\star(b\star u)
=(a\star b)\star u
=L_a(b)\star u
\qquad
\text{for all }a,b\in\A,\ u\in\F.
\]
Consequently, the \textbf{spread set}
\[
\C(\A)=\{L_a:a\in\A\}
\]
is contained in $\End_{\F}(\A)$.
Writing $n=\dim_{\F}\A$ and choosing an $\F$-basis of $\A$,
we may identify $\End_{\F}(\A)$ with $M_n(\F)$ and hence
regard $\C(\A)$ as a rank-metric code in $M_n(\F)$.
The map $a\mapsto L_a$ is additive, and every
$L_a$ with $a\neq0$ is invertible. Thus
\[
|\C(\A)|=|\A|=|\F|^n,
\qquad
d(\C(\A))=n.
\]
By \eqref{eq:singleton_rank}, $\C(\A)$ is an additive MRD code.
It also contains $I_n$, since $L_{1_{\A}}$ is the identity map.
Notice that the inclusion $\F\subseteq\cN_r(\A)$ does not,
in general, imply that $\C(\A)$ is $\F$-linear.

Conversely, let $\C\subseteq M_n(\F)$ be an additive MRD code
with minimum distance $n$. Then $|\C|=|\F|^n$, and every
nonzero matrix in $\C$ is invertible.
Choose $B\in\C\setminus\{0\}$ and put
\[
\C_0=B^{-1}\C.
\]
The code $\C_0$ is equivalent to $\C$ and contains $I_n$.
For any fixed $e\in\F^n\setminus\{0\}$, the evaluation map
\[
\operatorname{ev}_e:\C_0\longrightarrow\F^n,
\qquad
M\longmapsto Me,
\]
is an additive bijection. Indeed, its kernel is trivial,
because every nonzero matrix in $\C_0$ is invertible,
and its domain and codomain both have cardinality $|\F|^n$.
Let $\phi=\operatorname{ev}_e^{-1}$ and define
\[
a\star b=\phi(a)b,
\qquad a,b\in\F^n.
\]
This multiplication is additive in both arguments and has no
zero divisors. Moreover, $\phi(e)=I_n$ and $\phi(a)e=a$, so
\[
e\star a=a\star e=a
\qquad\text{for every }a\in\F^n.
\]
Therefore, $\A=(\F^n,+,\star)$ is a semifield with identity $e$
and spread set $\C_0$ and $\F$ embeds into $\cN_r(\A)$. 
Thus every additive MRD code in $M_n(\F)$ with minimum
distance $n$ is equivalent to the spread set of a semifield
of order $|\F|^n$ whose right nucleus contains a subfield
isomorphic to $\F$.

\subsection{Skew polynomial rings}\label{sec:skewpolynomial}

In this subsection, we recall the basic properties of skew polynomial rings and their quotients that will be used throughout the paper. For background on these rings, we
refer to \cite{jacobson2009finite,goodearl2004introduction,ore1933theory,gomez2014basic}.

Fix a generator $\sigma$ of $\Gal(\F_{q^n}/\F_q)$ and consider the \textbf{skew polynomial ring}
$
R=\F_{q^n}[X;\sigma]$.
The elements of $R$ are finite sums
\[
f=\sum_{i=0}^{r}\alpha_iX^i,\quad \alpha_i\in\F_{q^n},\]
with coefficients written on the left. Addition is coefficientwise,
whereas the product is obtained by distributivity from
\[
X\alpha=\sigma(\alpha)X, \quad \alpha\in\F_{q^n}.
\]
In particular,
$
(\alpha X^i)(\beta X^j)
=\alpha\,\sigma^i(\beta)X^{i+j}$, with $
\alpha,\beta\in\F_{q^n},\ i,j\geq0.$
For $f\ne0$, its degree is the largest index of a nonzero coefficient;
we also adopt the convention $\deg(0)=-\infty$. As in an ordinary
polynomial ring, one has
\[
\deg(fg)=\deg(f)+\deg(g),
\qquad
\deg(f+g)\leq\max\{\deg(f),\deg(g)\}
\]
for nonzero $f,g\in R$. Euclidean division in $R$ can be carried out with the quotient on the
left. Namely, given $f,g\in R$ with $g\ne0$, there are unique
$u,v\in R$ satisfying
\[
f=ug+v,
\qquad
v=0\ \text{or}\ \deg(v)<\deg(g).
\]
When $v=0$, we say that $g$ is a \textbf{right divisor} of $f$ and use the notation
$g\mid_r f$; equivalently, $f$ is a \textbf{left multiple} of $g$.
For nonzero $f_1,f_2\in R$, we denote their \textbf{monic greatest common right
divisor} and \textbf{monic least common left multiple} by
\[
a=\gcrd(f_1,f_2),
\qquad
b=\lclm(f_1,f_2),
\]
respectively. These polynomials are characterised by the identities
\[
Rf_1+Rf_2=Ra,
\qquad
Rf_1\cap Rf_2=Rb,
\]
where $Rf_i$ is the principal left ideal generated by $f_i$.
A polynomial $f$ of positive degree is \textbf{reducible} if
$f=gh$ for some $g,h\in R$ of positive degree, and
\textbf{irreducible} otherwise.
The multiplication in $R$ is noncommutative precisely when $n>1$,
and its centre is
\[
Z(R)=\F_q[X^n].
\]
Let $F(Y)\in\F_q[Y]$ be a monic polynomial of degree $s\geq1$.
The polynomial $F(X^n)$ is central, so the principal ideal it
generates is two-sided. We therefore obtain the quotient algebra
\[
R_F=\frac{R}{RF(X^n)}.
\]
Right division by $F(X^n)$ gives a unique representative of degree less
than $ns$ for every residue class. Thus
\[
R_F=
\left\{
\sum_{i=0}^{ns-1}\alpha_iX^i+RF(X^n):
\alpha_0,\ldots,\alpha_{ns-1}\in\F_{q^n}
\right\}.
\]
Throughout, the notation
\[
\overline a=a+RF(X^n)
\]
will refer to this representative $a$, and we write
$\deg(\overline a)=\deg(a)$. From now on, we assume that $F(Y)$ is monic and irreducible, with $F(Y)\neq Y$. The centre of the quotient
is naturally identified with
\[
\EF:=Z(R_F)\cong \frac{\F_q[Y]}{\F_q[Y]F(Y)},
\]
see e.g. \cite[Lemma~4.2]{gomez2019computing}.
Consequently, $\EF$ is
isomorphic to $\F_{q^s}$. The ideal $RF(X^n)$ is maximal among
the proper two-sided ideals of $R$. It follows that $R_F$ is a
central simple algebra over $\EF$. Since
\[
|R_F|=q^{n^2s}
\qquad\text{and}\qquad
|\EF|=q^s,
\]
its dimension over $\EF$ is $n^2$.
The Wedderburn--Artin theorem, together with the fact that every
finite division ring is a field, yields an $\EF$-algebra
isomorphism
\begin{equation}\label{eq:artin}
\mathcal M_F:R_F\stackrel{\sim}{\longrightarrow}M_n(\EF).
\end{equation}
We fix the isomorphism $\MF$ in \eqref{eq:artin}. If
$\mathcal M'_F:R_F\longrightarrow M_n(\EF)$ is another
$\EF$-algebra isomorphism, then the Skolem--Noether theorem \cite[Theorem 2.7.2]{gille2006central} yields
a matrix $P\in\GL_n(\EF)$ such that
$
\mathcal M'_F(\overline a)
=P\MF(\overline a)P^{-1}$ for every $\overline a\in R_F$.
Consequently,
\begin{equation}\label{eq:invariance}
\rk_{\EF}\bigl(\mathcal M'_F(\overline a)\bigr)
=\rk_{\EF}\bigl(\MF(\overline a)\bigr)
\qquad\text{for every }\overline a\in R_F.
\end{equation}
For the chosen isomorphism $\MF$, set
\[
\ker(\overline a):=\ker_{\EF}\bigl(\MF(\overline a)\bigr),
\qquad
\rk(\overline a):=\rk_{\EF}\bigl(\MF(\overline a)\bigr).
\]
Although $\ker(\overline a)$ depends on this choice, its dimension
does not: replacing $\MF$ by $\mathcal M'_F$ replaces the kernel
by $P\ker(\overline a)$. In particular,
\[
\rk(\overline a)=n-\dim_{\EF}\ker(\overline a).
\]
We shall use this rank notation
without further reference to the isomorphism $\MF$.

The rank admits the following description in terms of the greatest
common right divisor in $R$.

\begin{theorem}[see \textnormal{\cite[Proposition~7]{sheekey2020new}}]
\label{th:rankpolynomial_rephrased}
For every nonzero $\overline a=a+RF(X^n)\in R_F$,
\[
\rk(\overline a)
=n-\frac{1}{s}\deg\bigl(\gcrd(a,F(X^n))\bigr).
\]
\end{theorem}

The degree of $a$ gives a lower bound on the rank.
The following result applies when this bound is attained.

\begin{proposition}[see \textnormal{\cite[Theorem~6]{sheekey2020new}}]
\label{prop:bound-rank-skew}
Let $1\leq k<n$, and let
\[
0\neq\overline a
=\sum_{i=0}^{sk}\alpha_iX^i+RF(X^n)\in R_F,
\qquad \alpha_i\in\fqn.
\]
Then $\rk(\overline a)\geq n-k$. If equality holds, then
$\deg(\overline a)=sk$ and
\begin{equation}\label{eq:extreme-coefficient-norms}
\N_{\fqn/\fq}(\alpha_0)
=(-1)^{sk(n-1)}F(0)^k\,
\N_{\fqn/\fq}(\alpha_{sk}).
\end{equation}
\end{proposition}

\section{An MRD family extending Hughes--Kleinfeld semifields}
\label{sec:secondfamily}

Motivated by Hughes--Kleinfeld semifields, we introduce a family
of additive MRD codes in the skew polynomial framework described
above. More precisely, we work over a field $\fq$, where $q$ is a square and assume
that the matrix size $n$ is odd. The two extreme coefficients
are restricted to an index-two subfield of $\fqn$ and a scalar
multiple of that subfield, respectively. Unlike the corresponding
subfield in the Trombetti--Zhou construction, this subfield does
not contain $\fq$.
This replaces the nonsquare condition used in the
Trombetti--Zhou construction and leads to the constructions of MRD codes
in arbitrary characteristic, including characteristic two.

For every monic irreducible polynomial $F(Y)\in\fq[Y]$ of
degree $s$ with nonzero constant term, the construction yields
MRD codes in $M_n(\EF)$ of cardinality $q^{nsk}$ and minimum
distance $n-k+1$, for each $1\leq k<n$, provided that the
defining parameter satisfies the norm condition below.
The codes are linear over a proper subfield of $\fq$.
When $k=1$, they give semifield spread sets.

\medskip

Suppose that $q=q_0^2$, where $q_0$ is an arbitrary
prime power, and let $n\geq3$ be odd. Put
\[
\LL=\fqn,
\qquad
\LL'=\F_{q_0^n},
\qquad
\K_0=\F_{q_0}.
\]
Then $[\LL:\LL']=2$ and
\[
\LL'\cap\fq=\K_0.
\]
Let $\sigma$ be a generator of $\Gal(\LL/\fq)$.
Since $n$ is odd, its restriction to $\LL'$ generates
$\Gal(\LL'/\K_0)$. Consequently,
\begin{equation}\label{eq:HK-restricted-norm}
\N_{\LL/\fq}(a)
=
\N_{\LL'/\K_0}(a)\in\K_0
\qquad\text{for every }a\in\LL'.
\end{equation}

Let $F(Y)\in\fq[Y]$ be monic and irreducible of degree
$s\geq1$, with $F(Y)\neq Y$.
As in Section \ref{sec:skewpolynomial}, consider
\[
R=\LL[X;\sigma],
\qquad
R_F=\frac{R}{RF(X^n)}
\cong M_n(\EF),
\]
where $\EF\cong\F_{q^s}$.

For $1\leq k<n$ and $\gamma\in\LL^\times$, define
\begin{equation}\label{eq:HK-MRD-family}
\HH_k(\gamma,F)
=
\left\{
a+\sum_{i=1}^{sk-1}c_iX^i
+\gamma bX^{sk}+RF(X^n):
a,b\in\LL',\ c_i\in\LL
\right\}
\subseteq R_F.
\end{equation}

\begin{theorem}\label{th:HK-MRD}
Let $1\leq k<n$ and suppose that
\begin{equation}\label{eq:HK-norm-condition}
F(0)^k\N_{\LL/\fq}(\gamma)\notin\K_0.
\end{equation}
Then $\HH_k(\gamma,F)$ is a
$\K_0$-linear MRD code in $M_n(\EF)$ with minimum
distance $n-k+1$ and
\[
\dim_{\K_0}\HH_k(\gamma,F)=2nsk,
\qquad
|\HH_k(\gamma,F)|=q^{nsk}.
\]
\end{theorem}

\begin{proof}
Since $sk<ns$, the parametrization in
\eqref{eq:HK-MRD-family} is injective.
The code is $\K_0$-linear, and
\[
\dim_{\K_0}\HH_k(\gamma,F)
=n+(sk-1)2n+n=2nsk.
\]

Let
\[
\overline h
=
a+\sum_{i=1}^{sk-1}c_iX^i
+\gamma bX^{sk}+RF(X^n)
\]
be a nonzero codeword. By
\Cref{prop:bound-rank-skew},
$\rk(\overline h)\geq n-k$.
If $b=0$, its representative has degree less than
$sk$, so the equality case is excluded and
$\rk(\overline h)\geq n-k+1$.

Suppose that $b\neq0$ and
$\rk(\overline h)=n-k$. The equality case of \Cref{prop:bound-rank-skew} gives
\[
\frac{\N_{\LL/\fq}(a)}
     {\N_{\LL/\fq}(\gamma b)}
=
(-1)^{sk(n-1)}F(0)^k
=
F(0)^k,
\]
because $n$ is odd. Since $F(0)\neq0$, this also
implies $a\neq0$. Therefore, by
\eqref{eq:HK-restricted-norm},
\[
F(0)^k\N_{\LL/\fq}(\gamma)
=
\frac{\N_{\LL'/\K_0}(a)}
     {\N_{\LL'/\K_0}(b)}
\in\K_0,
\]
contrary to \eqref{eq:HK-norm-condition}.
Thus every nonzero codeword has rank at least
$n-k+1$.

Finally,
\[
|\HH_k(\gamma,F)|
=q_0^{2nsk}
=q^{nsk}
=|\EF|^{nk}.
\]
The Singleton-like bound \eqref{eq:singleton_rank}
therefore gives minimum distance exactly $n-k+1$.
\end{proof}

\begin{remark}
For every fixed $F$ and $k$, parameters satisfying
\eqref{eq:HK-norm-condition} exist by surjectivity
of $\N_{\LL/\fq}$. For a general $F$, the admissible
choices of $\gamma$ may depend on $k$. If
$F(0)\in\K_0^\times$, condition
\eqref{eq:HK-norm-condition} is equivalent to
$\N_{\LL/\fq}(\gamma)\notin\K_0$ and is therefore
independent of $k$.
\end{remark}

\begin{remark}
In characteristic two, the kernel of
$\Tr_{\fq/\K_0}$ is $\K_0$. Hence
\eqref{eq:HK-norm-condition} is equivalent to
\[
\Tr_{\fq/\K_0}
\left(F(0)^k\N_{\LL/\fq}(\gamma)\right)\neq0.
\]
\end{remark}

\subsection{From Hughes--Kleinfeld semifields to new semifields}
\label{ssec:HK-semifield-construction}

Let $\mathbb F$ be a finite field and let
$\tau\in\Aut(\mathbb F)$ be nontrivial. Choose
$\delta_0,\delta_1\in\mathbb F$ such that
\begin{equation}\label{eq:HK-classical-division}
w\tau(w)+\delta_1w-\delta_0\neq0
\qquad\text{for every }w\in\mathbb F.
\end{equation}
The Hughes--Kleinfeld multiplication on $\mathbb F^2$ is
\begin{equation}\label{eq:HK-classical-product}
(x,y)\circ(u,v)
=\bigl(xu+\delta_0\tau(y)v,\,
yu+\tau(x)v+\delta_1\tau(y)v\bigr).
\end{equation}
It defines a nonassociative semifield with identity $(1,0)$;
see \cite[Theorem~1]{hughes1960seminuclear}. We will also use the opposite multiplication, defined by
$(x,y)\circ^{\mathrm{op}}(u,v)=(u,v) \circ (x,y)$. 
Left multiplication in the opposite algebra is right
multiplication in the original one.

We now specialize to the fields used in our construction: $q=q_0^2$, odd $n\geq3$, $\LL=\F_{q^n}$,
$\LL'=\F_{q_0^n}$, and $\K_0=\F_{q_0}$.
Let $\sigma$ generate $\Gal(\LL/\fq)$ and put
$\tau=\sigma|_{\LL'}$.
For $\gamma\in\LL\setminus\LL'$, the decomposition
$\LL=\LL'\oplus\gamma\LL'$ determines unique
$\delta_0,\delta_1\in\LL'$ such that
\begin{equation}\label{eq:HK-field-realization-parameters}
\gamma\sigma(\gamma)=\delta_0+\gamma\delta_1.
\end{equation}
Take $\mathbb F=\LL'$ in \eqref{eq:HK-classical-product}
with these parameters. The norm criterion below determines
when this multiplication defines a semifield. Consider the additive isomorphism
\[
\Psi_\gamma:(\LL')^2\longrightarrow\LL,
\qquad (u,v)\longmapsto u+\gamma v.
\]
For right multiplication by $(a,b)$,
\eqref{eq:HK-field-realization-parameters} gives
\begin{align*}
\Psi_\gamma\bigl((u,v)\circ(a,b)\bigr)
&=a(u+\gamma v)+\gamma b\tau(u)
  +b(\delta_0+\gamma\delta_1)\tau(v)\\
&=az+\gamma b\sigma(z),
\qquad  z=u+\gamma v.
\end{align*}
Thus these right multiplication maps become
\begin{equation}\label{eq:HK-field-spread}
\mathcal T_\gamma
=\left\{T_{a,b}:z\longmapsto az+\gamma b\sigma(z):
a,b\in\LL'\right\}
\subseteq\End_{\fq}(\LL).
\end{equation}
They are the left multiplication maps of the opposite
algebra, whose product on $\LL$ is
\begin{equation}\label{eq:HK-field-product}
(a+\gamma b)\star z=az+\gamma b\sigma(z).
\end{equation}

\begin{proposition}\label{prop:HK-field-realization}
The Hughes--Kleinfeld condition
\eqref{eq:HK-classical-division} holds if and only if
\begin{equation}\label{eq:HK-classical-norm-criterion}
\N_{\LL/\fq}(\gamma)\notin\K_0.
\end{equation}
Under this condition, $\mathcal T_\gamma$ is the spread
set of an opposite Hughes--Kleinfeld semifield and is
represented in $R/R(X^n-1)$ by
\[
\HH_1(\gamma,Y-1)
=\{a+\gamma bX+R(X^n-1):a,b\in\LL'\}.
\]
\end{proposition}

\begin{proof}
The preceding calculation identifies the maps in
$\mathcal T_\gamma$ with all right multiplications.
Consequently, \eqref{eq:HK-classical-division} holds
exactly when every $T_{a,b}$ with $(a,b)\neq(0,0)$
is invertible.

If either $a$ or $b$ is zero, this invertibility is
immediate. If $ab\neq0$ and $T_{a,b}(z)=0$ for some
$z\neq0$, taking norms in
$\gamma\sigma(z)=-(a/b)z$ yields
\[
\N_{\LL/\fq}(\gamma)
=\N_{\LL/\fq}(-a/b)\in\K_0,
\]
by \eqref{eq:HK-restricted-norm}.

Conversely, suppose $\N_{\LL/\fq}(\gamma)\in\K_0$.
Surjectivity of $\N_{\LL'/\K_0}$ supplies
$c\in(\LL')^\times$ with
\[
\N_{\LL/\fq}(c)=\N_{\LL/\fq}(\gamma).
\]
Hence $\N_{\LL/\fq}(c/\gamma)=1$.
The map $z\mapsto\sigma(z)/z$ on $\LL^\times$ has
kernel $\fq^\times$ and image contained in the
norm-one subgroup. Comparing cardinalities shows that
its image is exactly that subgroup.
There is therefore $z\in\LL^\times$ such that
$\sigma(z)/z=c/\gamma$, and $T_{-c,1}(z)=0$.
This proves the equivalence.

Finally, the standard action of $R/R(X^n-1)$ on $\LL$
sends $a+\gamma bX$ to $T_{a,b}$, proving the last assertion.
\end{proof}

This identifies the Hughes--Kleinfeld subfamily that we
extend.
We now replace $Y-1$ by a monic irreducible polynomial
$F(Y)\in\fq[Y]$, with $F(Y)\neq Y$ and $\deg(F)=s\geq1$.
The corresponding extension of the two-term spread set is
\begin{equation}\label{eq:HK-full-distance-spread}
\C=\HH_1(\gamma,F)
=\left\{
a+\sum_{i=1}^{s-1}c_iX^i+\gamma bX^s+RF(X^n):
a,b\in\LL',\ c_i\in\LL
\right\}.
\end{equation}
Assume that $\gamma\in\LL^\times$ satisfies
\begin{equation}\label{eq:HK-semifield-norm}
F(0)\N_{\LL/\fq}(\gamma)\notin\K_0.
\end{equation}
For $F(Y)=Y-1$, this is precisely
\eqref{eq:HK-classical-norm-criterion}.
By \Cref{th:HK-MRD}, the set $\C$ has cardinality
$q^{ns}$ and every nonzero element is invertible in $R_F$.

To describe the multiplication associated with $\C$, we
follow the canonical representation of $R_F$ as an endomorphism
algebra given in \cite[Section~3.3]{sheekey2020new}.
Choose a monic irreducible right divisor $f$ of $F(X^n)$.
By \cite[Theorem~2]{sheekey2020new}, we have $\deg(f)=s$.
Put
\[
V_f=R/Rf,
\qquad
\mathbb E_f=\{z+Rf:z\in Z(R)\}.
\]
For $v\in R$ and $z\in Z(R)$, define
\[
(v+Rf)(z+Rf):=vz+Rf.
\]
This product is independent of the chosen representatives. The map
\[
\EF\longrightarrow\mathbb E_f,
\qquad z+RF(X^n)\longmapsto z+Rf
\quad(z\in Z(R)),
\]
is an isomorphism. Thus $\mathbb E_f$ is a field of order
$q^s$, and the product above makes $V_f$ a right vector
space over $\mathbb E_f$. We identify $\mathbb E_f$ with
$\EF$ through this isomorphism. As $\deg(f)=s$, we obtain
\begin{equation} \label{eq:Vf}
\dim_{\fq}V_f=ns,
\qquad
\dim_{\EF}V_f=\frac{ns}{s}=n.
\end{equation}

We can now regard the elements of $R_F$ as $\EF$-linear
maps on $V_f$ by setting
\begin{equation}\label{eq:HK-simple-module-action}
\begin{aligned}
\Lambda_f:R_F&\longrightarrow\End_{\EF}(V_f),\\
h+RF(X^n)&\longmapsto
\bigl(v+Rf\longmapsto hv+Rf\bigr).
\end{aligned}
\end{equation}
This is well defined because $Rf$ is a left ideal and,
for every $r,v\in R$,
we have $
rF(X^n)v=rvF(X^n)\in Rf.$
Moreover, the identity $h(vz)=(hv)z$ shows that these maps
are $\EF$-linear. Hence $\Lambda_f$ is a unital
$\EF$-algebra homomorphism. It is injective because $R_F$
is simple, and it is surjective because both algebras have
dimension $n^2$ over $\EF$. Choosing an $\EF$-basis of
$V_f$ therefore gives an isomorphism as in \eqref{eq:artin}.

We write
$\operatorname{rem}_f(h)$ for the remainder in the right
division of $h$ by $f$. With this convention,
\[
\Lambda_f\bigl(h+RF(X^n)\bigr)(v)
=\operatorname{rem}_f(hv).
\] 
Now, write
\[
f=\sum_{i=0}^{s-1}f_iX^i+X^s,
\qquad \theta=-\gamma f_0.
\]
By \Cref{th:rankpolynomial_rephrased}, the element $f+RF(X^n)$ has rank $n-1$. Hence
\Cref{prop:bound-rank-skew}, applied with $k=1$, gives
\[
\N_{\LL/\fq}(f_0)
=(-1)^{s(n-1)}F(0)=F(0).
\]
In particular, $f_0\neq0$ and
$
\N_{\LL/\fq}(\theta)
=-F(0)\N_{\LL/\fq}(\gamma)\notin\K_0$.
Since every element of $\LL'$ has norm in $\K_0$ by
\eqref{eq:HK-restricted-norm}, we obtain
$\theta\notin\LL'$ and
\[
\LL=\LL'\oplus\theta\LL'.
\]
Thus every $u\in V_f$ has a unique expression
\[
u=a+\theta b+\sum_{i=1}^{s-1}c_iX^i,
\qquad a,b\in\LL',\quad c_i\in\LL.
\]
Define
\begin{equation}\label{eq:HK-evaluation-section}
\Phi_{\gamma,f}(u)
=u+\gamma bf+RF(X^n).
\end{equation}
The identity
\[
u+\gamma bf
=a+\sum_{i=1}^{s-1}(c_i+\gamma bf_i)X^i
+\gamma bX^s
\]
shows that $\Phi_{\gamma,f}$ is a $\K_0$-linear
isomorphism from $V_f$ onto $\C$. 

\begin{theorem}\label{th:HK-explicit-semifield}
Assume that $F(0)\N_{\LL/\fq}(\gamma)\notin\K_0$.
Then the operation
\begin{equation}\label{eq:HK-semifield-product}
u\star_{\gamma,f}v
=\operatorname{rem}_f\bigl((u+\gamma bf)v\bigr)
\qquad(u,v\in V_f),
\end{equation}
where $b\in\LL'$ is uniquely determined by the above
expression for $u$, is $\K_0$-bilinear and defines
a semifield \[\A_{\gamma,f}=(V_f,+,\star_{\gamma,f})\]
of order $q^{ns}$ with identity $1+Rf$.
\end{theorem}

\begin{proof}
For each $u\in V_f$, put
\[
L_u:=\Lambda_f\bigl(\Phi_{\gamma,f}(u)\bigr),
\]
so that $u\star_{\gamma,f}v=L_u(v)$.
Since $\Phi_{\gamma,f}$ is $\K_0$-linear and $\Lambda_f$
is an $\EF$-algebra isomorphism, the map $u\mapsto L_u$
is $\K_0$-linear. Each $L_u$ is also $\K_0$-linear,
so $\star_{\gamma,f}$ is $\K_0$-bilinear. If $u\neq0$, then $\Phi_{\gamma,f}(u)$ is a nonzero
element of $\HH_1(\gamma,F)$ and is therefore invertible
by \Cref{th:HK-MRD}. Hence $L_u$ is bijective, and $\star_{\gamma,f}$ has
no zero divisors.

Finally, the decomposition corresponding to $u=1$ has $a=1$, $b=0$ and $c_i=0$ for $1\leq i<s$. Consequently,
$
\Phi_{\gamma,f}(1)=1+RF(X^n)$,
and
$$1\star_{\gamma,f}v=L_1(v)=\Lambda_f(\Phi_{\gamma,f}(1))(v)=\mathrm{rem}_f(v)=v\qquad\text{for every }v\in V_f.$$
Moreover, for every $u\in V_f$,
\[
u\star_{\gamma,f}1
=\operatorname{rem}_f(u+\gamma bf)=u,
\]
since $\deg(u)<s$ and $\gamma bf\in Rf$.
Thus $1+Rf$ is a two-sided identity.
\end{proof}

The comparison with the known semifield families is
carried out in \Cref{ssec:HK-semifield-comparison}.

\begin{remark}
For $F(Y)=Y-1$, the polynomial $f=X-1$ is a monic
irreducible right divisor of $F(X^n)=X^n-1$.
In this case, $V_f$ is identified with $\LL$ through its
constant representatives, and $\theta=-\gamma f_0=\gamma$.
For $u=a+\gamma b$, where $a,b\in\LL'$, we have
\[
u+\gamma bf=a+\gamma bX.
\]
Using $Xv=\sigma(v)X$ and
$\operatorname{rem}_{X-1}(X)=1$, we obtain
\[
\begin{aligned}
(a+\gamma b)\star_{\gamma,f}v
&=\operatorname{rem}_{X-1}\bigl((a+\gamma bX)v\bigr)\\
&=\operatorname{rem}_{X-1}
  \bigl(av+\gamma b\sigma(v)X\bigr)\\
&=av+\gamma b\sigma(v)
\end{aligned}
\qquad(v\in\LL).
\]
This is precisely the opposite Hughes--Kleinfeld
multiplication in \eqref{eq:HK-field-product}.
\end{remark}

\section{Adjoints and duality}
\label{sec:HK-adjoint-duality}

In this section, we determine the adjoint and the Delsarte dual
of the codes $\HH_k(\gamma,F)$ introduced in
Section~\ref{sec:secondfamily}. We first recall the description
of these operations in quotients of skew polynomial rings
from \cite{gomez2025adjoint}. We then show that our family is
closed under both operations, up to equivalence.
Throughout, we keep the notation of Section~\ref{sec:secondfamily},
and let $p$ denote the characteristic of $\fq$.

\subsection{Adjoints and duals in the skew polynomial framework}
\label{ssec:HK-duality-framework}

For an additive code $\C\subseteq M_n(\F)$, its \textbf{adjoint} and
\textbf{Delsarte dual} are
\[
\C^\top=\{A^\top:A\in\C\},
\qquad
\C^\perp=
\{B\in M_n(\F):
\Tr_{\F/\F_p}(\tr(AB^\top))=0
\text{ for every }A\in\C\},
\]
where $A^{\top}$ denotes the transpose matrix of $A$ and $\tr(\cdot)$ is the matrix trace.
If $\C$ is MRD with cardinality $|\F|^{nk}$ and minimum
distance $n-k+1$, with $1\leq k<n$, then $\C^\top$ has the
same parameters, whereas $\C^\perp$ is MRD with cardinality
$|\F|^{n(n-k)}$ and minimum distance $k+1$
\cite{delsarte1978bilinear,sheekey2016new}.

Let
\begin{equation}\label{eq:HK-reciprocal-polynomial}
\widehat F(Y)=F(0)^{-1}Y^sF(Y^{-1})
\end{equation}
be the monic reciprocal of $F(Y)$. Then $\widehat F$ is
irreducible of degree $s$ and
$\widehat F(0)=F(0)^{-1}$. Since $F(0)\neq0$, the class of
$X$ is invertible in both $R_F$ and $R_{\widehat F}$.
We use negative powers of $X$ to denote powers of this inverse. Since $R_F\cong M_n(\EF)$, fix an $\EF$-algebra isomorphism
\[
\MF:R_F\stackrel{\sim}{\longrightarrow} M_n(\EF).
\]
For a subset $\C\subseteq R_F$, its image $\MF(\C)$ is
the associated rank-metric code in $M_n(\EF)$.
By the Skolem--Noether theorem, any two such isomorphisms
differ by an inner automorphism of $M_n(\EF)$. Hence the
equivalence class of $\MF(\C)$ does not depend on the
chosen isomorphism; see \cite[Lemma~5.3]{gomez2025adjoint}.
The following result describes matrix transposition through
an anti-isomorphism between $R_F$ and $R_{\widehat F}$.

\begin{proposition}[see {\cite[Theorems~3.4 and~3.7]
{gomez2025adjoint}}]
\label{prop:HK-adjoint-framework}
The map
\begin{equation}\label{eq:HK-skew-adjoint}
\begin{aligned}
\Theta_F:R_F&\longrightarrow R_{\widehat F},\\
\sum_{i=0}^{ns-1}a_iX^i+RF(X^n)
&\longmapsto
\sum_{i=0}^{ns-1}\sigma^{-i}(a_i)X^{-i}
+R\widehat F(X^n)
\end{aligned}
\end{equation}
is a ring anti-isomorphism. Therefore, there exists an
$\EF$-algebra isomorphism
\[
\mathcal M_{\widehat F}:R_{\widehat F}
\stackrel{\sim}{\longrightarrow} M_n(\EF)\]
such that
\[
\MF(\overline{a})^\top=\mathcal M_{\widehat F}(\Theta_F(\overline{a}))
\qquad\text{for every }\overline{a}\in R_F.
\]
\end{proposition}

In the following, $\sim$ denotes equivalence of the corresponding
matrix codes. Whenever a code is written as a subset of $R_F$,
its adjoint and dual are understood through the isomorphism
$\MF$. In particular, Proposition~\ref{prop:HK-adjoint-framework}
gives
\[
\C^\top\sim\Theta_F(\C).
\]

To describe duality, for $\overline{a},\overline{b}\in R_F$, let $(\overline{a}\overline{b})_0$ denote
the constant coefficient of the unique representative of $\overline{a}\overline{b}$
of degree less than $ns$. By \cite[Proposition~4.1]
{gomez2025adjoint}, the form
\begin{equation}\label{eq:HK-Frobenius-form}
\langle \overline{a},\overline{b}\rangle_F=\Tr_{\LL/\F_p}\bigl((\overline{a}\overline{b})_0\bigr)
\end{equation}
is a nondegenerate Frobenius bilinear form on $R_F$.
For an additive subspace $\C\subseteq R_F$, put
\[
\C^{\perp_F}=
\{\overline{b}\in R_F:\langle \overline{a},\overline{b}\rangle_F=0
\text{ for every }\overline{a}\in\C\}.
\]
This orthogonal space is taken with respect to
\eqref{eq:HK-Frobenius-form}. By \cite[Theorem~4.2]{gomez2025adjoint}, there exists
$U\in\GL_n(\EF)$ such that
\[
\Tr_{\EF/\F_p}\bigl(\tr(\MF(\overline{a})\MF(\overline{b})U)\bigr)
=\langle \overline{a},\overline{b}\rangle_F
\qquad\text{for all }\overline{a},\overline{b}\in R_F.
\]
Consequently,
\begin{equation}\label{eq:HK-dual-transfer}
\MF(\C)^\perp
=\bigl(\MF(\C^{\perp_F})U\bigr)^\top
\sim\mathcal M_{\widehat F}
\bigl(\Theta_F(\C^{\perp_F})\bigr).
\end{equation}
Thus it suffices to compute $\C^{\perp_F}$ and then apply
$\Theta_F$.

\subsection{Adjoints and duals of the new family}
\label{ssec:HK-adjoint-dual-codes}

We first record a preliminary result that we will use below.

\begin{lemma}\label{lem:HK-trace-orthogonal}
Let $\xi\in\fq^\times$ satisfy
$\Tr_{\fq/\K_0}(\xi)=0$. Then 
\begin{equation}\label{eq:HK-trace-annihilator}
\left\{z\in\LL:
\Tr_{\LL/\F_p}(az)=0\text{ for every }a\in\LL'\right\}
=\xi\LL'.
\end{equation}
\end{lemma}

\begin{proof}
The kernel of $\Tr_{\fq/\K_0}$ has dimension one over $\K_0$,
so it contains a nonzero element $\xi$. Since $n$ is odd,
\[
\Tr_{\LL/\LL'}(\xi)
=\xi+\xi^{q_0^n}
=\xi+\xi^{q_0}=0.
\]
As $[\LL:\LL']=2$, it follows that
$
\ker\Tr_{\LL/\LL'}=\xi\LL'$.
For $a\in\LL'$ and $z\in\LL$, trace transitivity gives
\[
\Tr_{\LL/\F_p}(az)
=\Tr_{\LL'/\F_p}
\bigl(a\Tr_{\LL/\LL'}(z)\bigr).
\]
The nondegeneracy of the trace on $\LL'$ therefore
proves \eqref{eq:HK-trace-annihilator}. 
\end{proof}

The next result determines the adjoint and the dual of our
family. The equivalences hold for every nonzero $\gamma$,
independently of the MRD condition.

\begin{theorem}\label{th:HK-adjoint-dual}
Let $1\leq k<n$ and $\gamma\in\LL^\times$. Then
\begin{align}
\HH_k(\gamma,F)^\top
&\sim\HH_k(\gamma^{-1},\widehat F),
\label{eq:HK-adjoint-code}\\
\HH_k(\gamma,F)^\perp
&\sim\HH_{n-k}(F(0)\gamma,\widehat F).
\label{eq:HK-dual-code}
\end{align}
\end{theorem}

\begin{proof}
Put $\C=\HH_k(\gamma,F)$. We first determine the adjoint. For
\[
h=a+\sum_{i=1}^{sk-1}c_iX^i+\gamma bX^{sk},
\qquad a,b\in\LL',\quad c_i\in\LL,
\]
let $\overline{h}=h+RF(X^n) \in \C$. We have, in $R_{\widehat F}$,
\[
\begin{aligned}
\gamma^{-1}X^{sk}\Theta_F(\overline{h})
&=\gamma^{-1}X^{sk}
\left(a+\sum_{i=1}^{sk-1}\sigma^{-i}(c_i)X^{-i}
+\sigma^{-sk}(\gamma b)X^{-sk}\right)+R\widehat F(X^n)\\
&=b+\sum_{i=1}^{sk-1}
\gamma^{-1}\sigma^{sk-i}(c_i)X^{sk-i}
+\gamma^{-1}\sigma^{sk}(a)X^{sk}+R\widehat F(X^n).
\end{aligned}
\]
Since $\sigma^{sk}(\LL')=\LL'$ and the maps
$c\mapsto\gamma^{-1}\sigma^{sk-i}(c)$ are bijections of $\LL$
for every $1\leq i\leq sk-1$, the preceding expression
parametrizes precisely the elements of
$\HH_k(\gamma^{-1},\widehat F)$. Hence
\begin{equation}\label{eq:HK-adjoint-normalization}
\gamma^{-1}X^{sk}\Theta_F(\C)
=\HH_k(\gamma^{-1},\widehat F).
\end{equation}
Since the element $\gamma^{-1}X^{sk}$ is invertible, by
Proposition~\ref{prop:HK-adjoint-framework} we have Formula
\eqref{eq:HK-adjoint-code}.

We now determine the dual. Choose $\xi$ as in
Lemma~\ref{lem:HK-trace-orthogonal} and put
\[
\delta=\sigma^{-sk}\bigl((F(0)\gamma)^{-1}\bigr).
\]
We claim that
\begin{equation}\label{eq:HK-Frobenius-orthogonal}
\C^{\perp_F}=\xi\HH_{n-k}(\delta,F).
\end{equation}
Indeed, an arbitrary element of the space on the right has
the form $\overline{g}=g+RF(X^n)$, where
\[
g=\xi a'+\sum_{j=1}^{s(n-k)-1}d_jX^j
+\xi\delta b'X^{s(n-k)},
\qquad a',b'\in\LL',\quad d_j\in\LL.
\]
For $\overline{h}\in\C$ as above, the product $hg$ has degree at most
$ns$. The constant coefficient of the remainder of
$X^{ns}$ modulo $F(X^n)$ is $-F(0)$. Therefore,
\[
\begin{aligned}
(\overline{h}\overline{g})_0
&=\xi aa'-F(0)\gamma b\,
\sigma^{sk}(\xi\delta b')\\
&=\xi\bigl(aa'-b\sigma^{sk}(b')\bigr),
\end{aligned}
\]
because $\sigma(\xi)=\xi$ and
$\sigma^{sk}(\delta)=(F(0)\gamma)^{-1}$.
The element $aa'-b\sigma^{sk}(b')$ belongs to $\LL'$, so
Lemma~\ref{lem:HK-trace-orthogonal} gives
\[
\langle \overline{h},\overline{g}\rangle_F
=\Tr_{\LL/\F_p}
\bigl(\xi(aa'-b\sigma^{sk}(b'))\bigr)=0.
\]
Thus $\xi\HH_{n-k}(\delta,F)\subseteq\C^{\perp_F}$.
Both spaces have cardinality
\[
q^{ns(n-k)}=\frac{|R_F|}{|\C|}.
\]
This proves \eqref{eq:HK-Frobenius-orthogonal}. Since multiplication by $\xi$ is an equivalence,
\eqref{eq:HK-dual-transfer} and the adjoint formula already
proved give
\[
\C^{\perp}
\sim\HH_{n-k}(\delta,F)^\top
\sim\HH_{n-k}(\delta^{-1},\widehat F).
\]
Now $\delta^{-1}=F(0)\sigma^{-sk}(\gamma)$. Conjugation by
$X^{sk}$ in $R_{\widehat F}$ applies $\sigma^{sk}$ to all
coefficients and preserves $\LL'$. Consequently,
\[
X^{sk}\HH_{n-k}(\delta^{-1},\widehat F)X^{-sk}
=\HH_{n-k}(F(0)\gamma,\widehat F),
\]
which proves \eqref{eq:HK-dual-code}.
\end{proof}

The following corollary shows that the parameter transformations
in \Cref{th:HK-adjoint-dual} preserve the norm condition
in \Cref{th:HK-MRD}.

\begin{corollary}\label{cor:HK-adjoint-dual-MRD}
Suppose that
$
F(0)^k\N_{\LL/\fq}(\gamma)\notin\K_0$. 
Then the codes on the right-hand sides of
\eqref{eq:HK-adjoint-code} and \eqref{eq:HK-dual-code}
satisfy the corresponding norm conditions in
\Cref{th:HK-MRD}.
\end{corollary}

\begin{proof}
Since $\widehat F(0)=F(0)^{-1}$, we have
\[
\widehat F(0)^k\N_{\LL/\fq}(\gamma^{-1})
=\bigl(F(0)^k\N_{\LL/\fq}(\gamma)\bigr)^{-1}
\notin\K_0.
\]
Moreover, $F(0)\in\fq$ implies
$\N_{\LL/\fq}(F(0))=F(0)^n$, and hence
\[
\begin{aligned}
\widehat F(0)^{n-k}\N_{\LL/\fq}(F(0)\gamma)
&=F(0)^{-(n-k)}F(0)^n\N_{\LL/\fq}(\gamma)\\
&=F(0)^k\N_{\LL/\fq}(\gamma)\notin\K_0.
\end{aligned}
\]
The assertion follows from \Cref{th:HK-MRD}.
\end{proof}

\begin{remark}\label{rk:HK-adjoint-dual-parameters}
Conjugation by $X^j$ gives
\[
X^j\HH_\ell(\alpha,G)X^{-j}
=\HH_\ell(\sigma^j(\alpha),G)
\]
for every irreducible monic polynomial $G \in \F_q[Y]$ with $G(0) \neq 0$, $1\leq\ell<n$,
$\alpha\in\LL^\times$ and integer $j$.
Thus the formulas in \Cref{th:HK-adjoint-dual} can
equivalently be written as
\[
\begin{aligned}
\HH_k(\gamma,F)^\top
&\sim\HH_k\bigl(\sigma^{s(n-k)}(\gamma^{-1}),
\widehat F\bigr),\\
\HH_k(\gamma,F)^\perp
&\sim\HH_{n-k}\bigl(F(0)\sigma^{sk}(\gamma),
\widehat F\bigr).
\end{aligned}
\]

\end{remark}

\begin{remark}\label{rk:HK-duality-Yminusone}
When $s=1$ and $F(Y)=Y-1$, we have $\widehat F=F$ and
$F(0)=-1\in\K_0^\times$. Therefore,
\[
\HH_k(\gamma,Y-1)^\top
\sim\HH_k(\gamma^{-1},Y-1),
\qquad
\HH_k(\gamma,Y-1)^\perp
\sim\HH_{n-k}(\gamma,Y-1).
\]
\end{remark}

\section{Nuclear parameters}
\label{sec:HK-nuclear-parameters}

Nuclear parameters are important structural invariants of MRD
codes and semifields. They are defined in terms of the idealisers,
centraliser and centre for MRD codes, and the nuclei and centre
for semifields. In this section, we recall these structures and
determine them for the codes $\HH_k(\gamma,F)$ and the semifields
$\A_{\gamma,f}$ introduced in Section~\ref{sec:secondfamily}. We first compute their
idealisers for $1\leq k\leq(n-1)/2$, and then use the duality
formula in \Cref{th:HK-adjoint-dual} to extend the computation
to the remaining values of $k$. We also determine the
centraliser and the centre, including the full-distance case. Finally, we determine the nuclei of the semifields arising from our construction.

\subsection{Idealisers, centralisers and nuclear parameters}
\label{ssec:nuclear-parameters}

Let $\F$ be a finite field and let $\C\subseteq M_n(\F)$ be an
additive rank-metric code. Its \textbf{left idealiser},
\textbf{right idealiser}, \textbf{centraliser} and \textbf{centre} are,
respectively,
\begin{align*}
\lid(\C)&=\{A\in M_n(\F):A\C\subseteq\C\},\\
\rid(\C)&=\{B\in M_n(\F):\C B\subseteq\C\},\\
\Cen(\C)&=\{A\in M_n(\F):AM=MA\text{ for every }M\in\C\},\\
Z(\C)&=\lid(\C)\cap\Cen(\C).
\end{align*}
These are subrings of $M_n(\F)$; see e.g.
\cite{lunardon2018nuclei,sheekey2020new}.
For an $\F$-linear MRD code in $M_n(\F)$ with minimum distance
greater than one, both idealisers are finite fields by
\cite[Corollary~5.6]{lunardon2018nuclei}. Each is isomorphic
to a subfield of the extension of degree $n$ of $\F$ by
\cite[Theorem~3.1]{longobardi2024standard}.

The following result describes the behaviour of these objects
under the equivalence.

\begin{proposition}[see \textnormal{\cite[Proposition~4]{sheekey2020new}}]
\label{prop:idequiv}
Suppose that $\C'=U\C^\rho V$, where $U,V\in\GL_n(\F)$ and
$\rho\in\Aut(\F)$. Then
\[
\lid(\C')=U\lid(\C)^\rho U^{-1},
\qquad
\rid(\C')=V^{-1}\rid(\C)^\rho V.
\]
If both $\C$ and $\C'$ contain $I_n$, then also
\[
\Cen(\C')=U\Cen(\C)^\rho U^{-1},
\qquad
Z(\C')=UZ(\C)^\rho U^{-1}.
\]
In particular, the corresponding sizes are invariant
under equivalence.
\end{proposition}

Therefore, the orders
of the idealisers are invariant under equivalence, and the
same holds for the centraliser and the centre when both
codes contain the identity. This fact leads to the following definition.

\begin{definition}
\label{def:nuclear-parameters}
Let $\C\subseteq M_n(\F)$ be an additive MRD code. Choose a code
$\C_0$ equivalent to $\C$ and containing $I_n$. The
\emph{nuclear parameters} of $\C$ are
\[
\nu(\C)=
\bigl(|\C|,|\lid(\C_0)|,|\rid(\C_0)|,
|\Cen(\C_0)|,|Z(\C_0)|\bigr).
\]
\end{definition}

Such a representative exists because an MRD code contains an
invertible matrix \cite[Lemma 2.1]{lunardon2018nuclei}: if $B\in\C$ is invertible, one may take
$\C_0=B^{-1}\C$. Proposition~\ref{prop:idequiv} shows that the
definition does not depend on the chosen representative.

A useful distinction between the semifield case and the remaining
MRD codes is provided by the following result.

\begin{theorem}[see \textnormal{\cite[
Proposition~5.12 and Theorem~5.13]{gomez2025adjoint}}]
\label{th:centraliser-mrd}
Let $\C\subseteq M_n(\F)$ be an additive MRD code.
Then $\Cen(\C)$ is a finite field containing the scalar matrices
$\F I_n$. If $d(\C)<n$, then
\[
\Cen(\C)=\F I_n.
\]
\end{theorem}

When $d(\C)=n$, the centraliser can be strictly larger than
$\F I_n$, see \cite[Remark 5.14]{gomez2025adjoint}.
Finally, we recall the behaviour of the idealisers under adjoints and
Delsarte duality. Although the following result is stated for codes linear
over the ambient field, the same proof applies to additive
codes, using the trace pairing that defines
the Delsarte dual.

\begin{lemma}[see {\cite[Proposition~4.2]
{lunardon2018nuclei}}]
\label{lem:HK-idealisers-duality}
Let $\C\subseteq M_n(\EF)$ be an additive rank-metric code.
Then
\begin{align}
\lid(\C^\top)&=\rid(\C)^\top,
&\rid(\C^\top)&=\lid(\C)^\top,
\label{eq:HK-idealisers-adjoint}\\
\lid(\C^\perp)&=\lid(\C)^\top,
&\rid(\C^\perp)&=\rid(\C)^\top.
\label{eq:HK-idealisers-dual}
\end{align}
\end{lemma}

\medskip

We now determine the nuclear parameters of the codes
$\HH_k(\gamma,F)$. Throughout, we retain the notation of
Section~\ref{sec:secondfamily}. We identify $\LL$, $\LL'$ and $\K_0$ with their images in
$R_F$ under the embedding $a\mapsto a+RF(X^n)$.
Via the $\EF$-algebra isomorphism
$\MF:R_F\stackrel{\sim}{\longrightarrow} M_n(\EF)$ fixed in
Section~\ref{sec:HK-adjoint-duality}, the idealisers,
centraliser and centre of an additive subspace
$\C\subseteq R_F$ are identified with the corresponding
subrings of $R_F$. Thus
\begin{align*}
\lid(\C)&=\{\overline{u}\in R_F:\overline{u}\C\subseteq\C\},\\
\rid(\C)&=\{\overline{u}\in R_F:\C \overline{u}\subseteq\C\},\\
\Cen(\C)&=\{\overline{u}\in R_F:\overline{u}\overline{h}=\overline{h}\overline{u}\text{ for every }\overline{h}\in\C\},\\
Z(\C)&=\lid(\C)\cap\Cen(\C).
\end{align*}

The next lemma determines the idealisers in the range where
products of representatives of codewords have degree less
than $ns$.

\begin{lemma}\label{lem:HK-idealisers-small-k}
Let $\gamma\in\LL^\times$ and
$1\leq k\leq(n-1)/2$. Then
\[
\lid\bigl(\HH_k(\gamma,F)\bigr)
=\rid\bigl(\HH_k(\gamma,F)\bigr)
=\LL'.
\]
\end{lemma}

\begin{proof}
Put $\C=\HH_k(\gamma,F)$.
Since $\sigma(\LL')=\LL'$, the definition of $\C$ gives
\begin{equation}\label{eq:HK-subfield-in-idealisers}
\LL'\subseteq\lid(\C)\cap\rid(\C).
\end{equation}
Moreover, $1\in\C$, so
$\lid(\C),\rid(\C)\subseteq\C$.

Let $ \overline{u}=u+RF(X^n)$ be a nonzero element of either idealiser. Since $\overline{u}\in\C$, we have $\deg(u)\leq ks$.
Also, $\gamma X^{sk}+RF(X^n)\in\C$ and
\[
\deg\bigl(u\gamma X^{ks}\bigr)
=\deg\bigl(\gamma X^{ks} u\bigr)
=\deg(u)+sk\leq2sk\leq s(n-1)<ns.
\]
If $\overline{u}\in\lid(\C)$, then
$u(X)\gamma X^{ks}+RF(X^n)\in\C$; if
$\overline{u}\in\rid(\C)$, then
$\gamma X^{ks} u(X)+RF(X^n)\in\C$.
In either case, the product is already the representative
of degree less than $ns$ of its class. Since every element
of $\C$ has such a representative of degree at most $ks$,
we obtain $\deg(u)+ks\leq ks$, and hence $\deg(u)=0$.
The constant coefficient of an element of $\C$ belongs
to $\LL'$, so $u\in\LL'$. Together with
\eqref{eq:HK-subfield-in-idealisers}, this proves the assertion.
\end{proof}

We now determine the idealisers for every admissible value
of $k$.

\begin{proposition}\label{prop:HK-idealisers}
Let $1\leq k<n$ and $\gamma\in\LL^\times$. Then
\begin{equation}\label{eq:HK-idealisers}
\lid\bigl(\HH_k(\gamma,F)\bigr)
=\rid\bigl(\HH_k(\gamma,F)\bigr)
=\LL'.
\end{equation}
\end{proposition}

\begin{proof}
The assertion for $1\leq k\leq(n-1)/2$ follows from
Lemma~\ref{lem:HK-idealisers-small-k}.
Assume that $(n+1)/2\leq k<n$ and put
\[
\C=\HH_k(\gamma,F),
\qquad
\C'=\HH_{n-k}(F(0)\gamma,\widehat F).
\]
By \Cref{th:HK-adjoint-dual}, $\C^\perp\sim\C'$.
Since $1\leq n-k\leq(n-1)/2$,
Lemma~\ref{lem:HK-idealisers-small-k}, applied in
$R_{\widehat F}$, gives
\[
\lid(\C')=\rid(\C')=\LL'.
\]
Using Lemma~\ref{lem:HK-idealisers-duality} and invariance
under equivalence, we obtain
\[
\begin{aligned}
|\lid(\C)|&=|\lid(\C^\perp)|=|\lid(\C')|=q_0^n,\\
|\rid(\C)|&=|\rid(\C^\perp)|=|\rid(\C')|=q_0^n.
\end{aligned}
\]
The inclusion
$\LL'\subseteq\lid(\C)\cap\rid(\C)$ holds for every
$1\leq k<n$, by the definition of $\C$ and
$\sigma(\LL')=\LL'$. Comparing cardinalities proves
\eqref{eq:HK-idealisers}.
\end{proof}

\begin{theorem}\label{th:HK-parameters}
Let $2\leq k<n$ and $\gamma\in\LL^\times$, and suppose that
$
F(0)^k\N_{\LL/\fq}(\gamma)\notin\K_0$.
Then $\C=\HH_k(\gamma,F)$ satisfies
\[
\lid(\C)=\rid(\C)=\LL',
\qquad
\Cen(\C)=\EF,
\qquad
Z(\C)=\K_0.
\]
In particular, its nuclear parameters are
\begin{equation}\label{eq:HK-nuclear-parameters}
\nu(\C)=\bigl(q^{nsk},q_0^n,q_0^n,q^s,q_0\bigr).
\end{equation}
\end{theorem}

\begin{proof}
By \Cref{th:HK-MRD}, the code $\C$ is additive MRD,
with cardinality $q^{nsk}$ and minimum distance
$n-k+1<n$. Therefore, \Cref{th:centraliser-mrd} gives
\[
\Cen\bigl(\MF(\C)\bigr)=\EF I_n.
\]
Since $\MF$ is an $\EF$-algebra isomorphism, this is
equivalent to $\Cen(\C)=\EF$ inside $R_F$. Moreover, \Cref{prop:HK-idealisers} yields
$\lid(\C)=\rid(\C)=\LL'$. Consequently,
\[
Z(\C)=\lid(\C)\cap\Cen(\C)=\LL'\cap\EF.
\]
Here $\LL\cap\EF=\fq$: indeed, a constant
$a\in\LL$ belongs to $Z(R_F)=\EF$ precisely when
$\sigma(a)=a$. As $n$ is odd, $\LL'\cap\fq=\K_0$,
and hence $Z(\C)=\K_0$.
The formula for $\nu(\C)$ follows.
\end{proof}

\subsection{Semifield nuclei}
\label{ssec:HK-full-distance}

We now determine the nuclei and the centre of the semifields
constructed in \Cref{th:HK-explicit-semifield}. These correspond
to the case $k=1$, where the associated MRD codes have minimum
distance $n$. We treat this case separately because the conclusion of \Cref{th:centraliser-mrd}
requires minimum distance strictly less than $n$. On the other hand, the
idealiser computation in \Cref{prop:HK-idealisers}
also applies to $k=1$ and determines the left and middle
nuclei, as explained below.

Throughout this subsection, assume that $\gamma\in\LL^\times$
satisfies \eqref{eq:HK-semifield-norm}, and put
\[
\C=\HH_1(\gamma,F),\qquad V=V_f=R/Rf.
\]

\textbf{We restrict our attention to the case $s\geq2$}.
For $s=1$, the semifields $\A_{\gamma,f}$ are opposite
Hughes--Kleinfeld semifields.
Indeed, write
$
F(Y)=Y-c,$ and $ f=X-\alpha,$
where $c\in\fq^\times$ and
$\N_{\LL/\fq}(\alpha)=c$.
Put $\theta=\gamma\alpha$.
The hypothesis \eqref{eq:HK-semifield-norm} gives
\[
\N_{\LL/\fq}(\theta)
=c\N_{\LL/\fq}(\gamma)\notin\K_0.
\]
Consequently,
\[
\LL=\LL'\oplus\theta\LL'.
\]
For $u=a+\theta b$, with $a,b\in\LL'$, the multiplication
in \eqref{eq:HK-semifield-product} becomes
\[
u\star_{\gamma,f}v
=av+\theta b\sigma(v).
\]
Thus \Cref{prop:HK-field-realization}, with $\theta$
in place of $\gamma$, identifies $\A_{\gamma,f}$ with
an opposite Hughes--Kleinfeld semifield.

Recall that $\EF=Z(R_F)\cong\F_{q^s}$ and
$\dim_{\EF}V=n$, cf. \eqref{eq:Vf}. We use the $\EF$-algebra isomorphism
\[
\Lambda_f:R_F\longrightarrow\End_{\EF}(V)
\]
introduced in \eqref{eq:HK-simple-module-action}.
In particular, $\Lambda_f(\lambda)=\lambda \id_V$ for every
$\lambda\in\EF$. Let $\star=\star_{\gamma,f}$ be the multiplication of
$\A_{\gamma,f}$, and let $e=1+Rf$ be its identity.
By construction, its left multiplication spread set is
\[
\mathcal S=\C(\A_{\gamma,f})=\Lambda_f(\C).
\]
For $x,y\in V$, write
\[
L_x(y)=x\star y,\qquad R_x(y)=y\star x.
\]
In particular, $L_e=\id_V$ and $L_x(e)=x$ for every $x\in V$.

For a left multiplication spread set, we have
\begin{equation}\label{eq:nuclei-spread-invariants}
\begin{aligned}
\cN_\ell(\A_{\gamma,f})&\cong\lid(\mathcal S),&
\cN_m(\A_{\gamma,f})&\cong\rid(\mathcal S),\\
\cN_r(\A_{\gamma,f})&\cong\Cen(\mathcal S),&
Z(\A_{\gamma,f})&\cong Z(\mathcal S),
\end{aligned}
\end{equation}
where the idealisers, centraliser and centre in this display
are computed in $\End_{\F_p}(V)$, with $p$ the characteristic
of $\fq$; see \cite[Proposition~5]{sheekey2020new}.
The first two identifications are induced by $x\mapsto L_x$,
and the third by $c\mapsto R_c$.

Since $\id_V\in\mathcal S$, every element of either idealiser
in $\End_{\F_p}(V)$ belongs to $\mathcal S$ and is therefore
$\EF$-linear. Hence these idealisers coincide with those
computed in $\End_{\EF}(V)$. By \Cref{prop:HK-idealisers},
\[
\lid(\mathcal S)=\rid(\mathcal S)=\Lambda_f(\LL').
\]
Consequently,
\begin{equation}\label{eq:HK-left-middle-nuclei}
\cN_\ell(\A_{\gamma,f})
\cong\cN_m(\A_{\gamma,f})\cong\LL'.
\end{equation}
It remains to determine the right nucleus and the centre.

\begin{theorem}\label{th:HK-right-nucleus}
The right nucleus of $\A_{\gamma,f}$ is
\[
\cN_r(\A_{\gamma,f})
=\{\lambda e:\lambda\in\EF\}
\cong\EF\cong\F_{q^s}.
\]
\end{theorem}

\begin{proof}
Consider the centraliser of $\mathcal S$ in the full ring
of additive endomorphisms of $V$:
\[
\mathcal Z=
\left\{
D\in\End_{\F_p}(V):
D\circ\Lambda_f(\bar h)=\Lambda_f(\bar h)\circ D
\text{ for every }\bar h\in\C
\right\}.
\]
By the centraliser description of the right nucleus,
applied over $\F_p$, we have
\begin{equation}\label{eq:HK-absolute-centraliser}
\mathcal Z
=\{R_c:c\in\cN_r(\A_{\gamma,f})\},
\end{equation}
see \cite[Proposition~5(iii)]{sheekey2020new}.
Indeed, if $D\in\mathcal Z$ and $c=D(e)$, then
\[
D(x)=D(L_x(e))=L_x(D(e))=x\star c
\qquad\text{for every }x\in V.
\]
Thus $D=R_c$, and the relations $R_cL_x=L_xR_c$ are
equivalent to
\[
(x\star y)\star c=x\star(y\star c)
\qquad\text{for every }x,y\in V.
\]
The converse follows from the same identities. We now prove that
\begin{equation}\label{eq:HK-absolute-centraliser-scalars}
\mathcal Z=\{\lambda \id_V:\lambda\in\EF\}.
\end{equation}
Since every element of $\mathcal S$ is $\EF$-linear,
every scalar map $\lambda \id_V$, with $\lambda\in\EF$,
belongs to $\mathcal Z$.

For the reverse inclusion, let $D\in\mathcal Z$.
For $h\in R$, write $\bar h=h+RF(X^n)$.
Since $s\geq2$, by the definition of $\C$,
\[
\overline{aX}=\bar a\,\bar X\in\C
\qquad\text{for every }a\in\LL.
\]
In particular, $\bar X$ is a nonzero element of $\C$,
so $\Lambda_f(\bar X)$ is invertible. Since $D$ commutes with
$\Lambda_f(\bar X)$, it also commutes with its inverse.
For every $a\in\LL$, we have
\[
\Lambda_f(\bar a)
=\Lambda_f(\overline{aX})\circ\Lambda_f(\bar X)^{-1}.
\]
Both factors on the right commute with $D$. Hence $D$
commutes with $\Lambda_f(\bar a)$ for every $a\in\LL$, as well
as with $\Lambda_f(\bar X)$. Thus, 
\begin{equation}\label{eq:HK-centraliser-generators}
D\circ\Lambda_f(\bar a)=\Lambda_f(\bar a)\circ D
\quad(a\in\LL),\qquad
D\circ\Lambda_f(\bar X)=\Lambda_f(\bar X)\circ D.
\end{equation}
Every element $\bar h\in R_F$ has a unique representative
\[
h=\sum_{j=0}^{ns-1}a_jX^j,\qquad a_j\in\LL,
\]
and hence
\[
\Lambda_f(\bar h)
=\sum_{j=0}^{ns-1}
\Lambda_f(\bar a_j)\circ\Lambda_f(\bar X)^j.
\]
By \eqref{eq:HK-centraliser-generators} and the additivity
of $D$, we obtain
\[
D\circ\Lambda_f(\bar h)=\Lambda_f(\bar h)\circ D
\qquad\text{for every }\bar h\in R_F.
\]
In particular, $D$ commutes with $\Lambda_f(\lambda)=\lambda \id_V$
for every $\lambda\in\EF$. Therefore,
\[
D(\lambda v)=\lambda D(v)
\qquad\text{for every }\lambda\in\EF,\ v\in V,
\]
so $D$ is $\EF$-linear.

By the surjectivity of $\Lambda_f$, there is a unique
$\bar d\in R_F$ such that $D=\Lambda_f(\bar d)$.
The preceding commutation relations give
\[
\Lambda_f(\bar d\,\bar h)=\Lambda_f(\bar h\,\bar d)
\qquad\text{for every }\bar h\in R_F.
\]
By injectivity of $\Lambda_f$, we have
$\bar d\,\bar h=\bar h\,\bar d$ for every $\bar h\in R_F$.
Thus $\bar d\in Z(R_F)=\EF$, proving
\eqref{eq:HK-absolute-centraliser-scalars}. Combining \eqref{eq:HK-absolute-centraliser} and
\eqref{eq:HK-absolute-centraliser-scalars}, and evaluating
at $e$, we obtain
\[
\cN_r(\A_{\gamma,f})=\{\lambda e:\lambda\in\EF\},
\qquad R_{\lambda e}=\lambda \id_V.
\]
\end{proof}

For a semifield $\A$, the \emph{nuclear parameters}
of $\A$ are the ordered tuple
\begin{equation}\label{eq:semifield-nuclear-parameters}
\nu(\A)=
\bigl(|\A|,|\cN_\ell(\A)|,|\cN_m(\A)|,
|\cN_r(\A)|,|Z(\A)|\bigr).
\end{equation}

Isotopic semifields have isomorphic corresponding nuclei and
centres. Hence their nuclear parameters coincide. In particular,
semifields with distinct nuclear parameters are not isotopic.
We will use these invariants in the comparison with known
semifields.

\begin{corollary}\label{cor:HK-semifield-nuclei}
Let $s \geq 2$.
Then $|\A_{\gamma,f}|=q^{ns}$ and
\begin{equation}\label{eq:HK-explicit-semifield-nuclei}
\cN_\ell(\A_{\gamma,f})\cong\cN_m(\A_{\gamma,f})\cong\LL',\qquad
\cN_r(\A_{\gamma,f})\cong\EF,\qquad
Z(\A_{\gamma,f})\cong\K_0.
\end{equation}
In particular, its nuclear parameters are
\begin{equation}\label{eq:HK-full-distance-parameters}
\nu(\A_{\gamma,f})
=\bigl(q^{ns},q_0^n,q_0^n,q^s,q_0\bigr)
=\bigl(q_0^{2ns},q_0^n,q_0^n,q_0^{2s},q_0\bigr).
\end{equation}
\end{corollary}

\begin{proof}
For $\A_{\gamma,f}$, the left and middle nuclei follow
from \eqref{eq:HK-left-middle-nuclei}, and the right nucleus
is given by \Cref{th:HK-right-nucleus}.
By \eqref{eq:HK-absolute-centraliser-scalars}, the centraliser
of $\mathcal S$ in $\End_{\F_p}(V)$ is $\EF \id_V$.
Its intersection with the left idealiser is
\[
\Lambda_f(\LL')\cap\EF \id_V
=\Lambda_f(\LL'\cap\EF)
=\Lambda_f(\K_0)=\K_0 \id_V,
\]
since $\LL\cap\EF=\fq$ and $\LL'\cap\fq=\K_0$.
By \eqref{eq:nuclei-spread-invariants}, the centre of
$\A_{\gamma,f}$ is therefore
\[
Z(\A_{\gamma,f})=\{\lambda e:\lambda\in\K_0\}\cong\K_0.
\]
This proves the result. 
\end{proof}


\section{Comparison}
\label{sec:known-mrd}
\label{ssec:HK-newness}

The aim of this section is to establish parameter ranges for
which the codes $\HH_k(\gamma,F)$ are inequivalent to the
known MRD families considered below, and the associated
semifields $\A_{\gamma,f}$ are not isotopic to the known
semifield families. We also exclude
equivalence to adjoints and Delsarte duals of these MRD
codes, and isotopy to members of the Knuth orbits of these
semifields. Our arguments use the nuclear parameters
together with the dimension of the $\fq$-span when the
nuclear parameters coincide.

\subsection{Comparison with known MRD codes}
\label{ssec:HK-parameter-comparison}
\label{ssec:knownmrd}
\label{ssec:known-skew-mrd}

Table~\ref{tab:HK-comparison} collects the known families of
additive MRD codes used in the comparison with
$\HH_k(\gamma,F)$, together with their nuclear parameters,
minimum distances and references. We restrict to the range
$2\leq k\leq n-2$, corresponding to minimum distance
$3\leq d\leq n-1$. The semifield case $d=n$ will be discussed
in Section~\ref{ssec:HK-semifield-comparison}.
The nuclear parameters are taken in the sense of
\Cref{def:nuclear-parameters}. We briefly recall the polynomial
models for these constructions and fix the notation used in the
table.

Let $Q=p^u$ be a prime power. The 
constructions in rows I)--VI) admit the standard linearised
polynomial representation
\[
R/R(X^n-1)\cong
\End_{\F_Q}(\F_{Q^n})\cong M_n(\F_Q),
\]
where $R=\F_{Q^n}[X;\sigma]$ and
$\sigma(z)=z^{Q^j}$, with $\gcd(j,n)=1$.
Under this identification, the class of
$\sum_i a_iX^i$ corresponds to the $\F_Q$-linear map
\[
z\longmapsto\sum_i a_i\sigma^i(z).
\]

The constructions from skew polynomial quotients use instead
\[
R'/R'G(X^n)\cong M_n(\F_{p^{at}}),
\]
where $R'=\F_{p^{an}}[X;\sigma]$,
$\sigma(z)=z^{p^{aj}}$, $\gcd(j,n)=1$, and
$G(Y)\in\F_{p^a}[Y]$ is monic and irreducible of degree
$t$, with $G(0)\neq0$; see \eqref{eq:artin}.
Thus we impose
\[
at=u
\]
when comparing these codes in the same matrix algebra
$M_n(\F_Q)$.
We denote by $S_k(\eta,\rho,G)$ and $D_k(\gamma,G)$ the
constructions of \cite[Theorem~7]{sheekey2020new} and
\cite[Theorem~6.1]{lobillo2025quotients}, respectively.
For $\eta=0$, the code $S_k(0,\id,G)$ consists of all
classes represented by polynomials of degree less than $tk$.
Taking $t=1$ and $G(Y)=Y-1$ gives the generalized Gabidulin
codes for $\eta=0$ and the additive generalized twisted
Gabidulin codes for $\eta\neq0$, while $D_k(\gamma,G)$
gives the Trombetti--Zhou codes. Pumpl\"un \cite{pumpluen2026skew} proposes a more general
skew-polynomial construction and establishes criteria for the
MRD property. Over finite fields, no additional explicit
parameter family yielding new MRD codes with minimum distance
$d<n$ is exhibited there. In particular,
\cite[Example~4.4]{pumpluen2026skew} leaves the determination
of the admissible parameters open. Accordingly, this
construction is not included as a separate row in the table.

All rows of Table~\ref{tab:HK-comparison} are understood
under the existence conditions of the cited constructions
and the parameter restriction $2\leq k\leq n-2$.
In particular, only MRD instances are included. Their
centralisers consist of the scalar matrices over $\F_Q$ by
\Cref{th:centraliser-mrd}, so the fourth entry of each tuple
is $Q$.
The symbol $\ast$ denotes an idealiser order that may depend
on the particular code and will not be needed in the
comparison.

For the twisted families, write $\rho(z)=z^{p^h}$, with
$0\leq h<un$ in row II) and $0\leq h<an$ in row VII).
In the Tables \ref{tab:parameters} and \ref{tab:HK-semifield-comparison}, the notation $(a,b)$ and $(a,b,c)$ denote $\gcd(a,b)$ and $\gcd(a,b,c)$, respectively, and $d$ denotes
the minimum distance.

\begin{table}[!htbp]
\centering
\footnotesize
\linespread{1.08}\selectfont
\setlength{\tabcolsep}{4pt}
\renewcommand{\arraystretch}{1.35}
\renewcommand{\tabularxcolumn}[1]{m{#1}}

\begin{tabularx}{\linewidth}{|
c|
>{\centering\arraybackslash}X|
>{\centering\arraybackslash}m{.385\linewidth}|
>{\centering\arraybackslash}m{.205\linewidth}|}
\hline
& \textbf{Family}
& \textbf{Nuclear parameters}
& \textbf{Notes} \\
\hline

I) & (Generalized) Gabidulin codes
\newline\cite{delsarte1978bilinear,gabidulin1985theory,Gabidulins}
& $\begin{gathered}
(Q^{nk},Q^n,Q^n,Q,Q)\\[2pt]
d=n-k+1
\end{gathered}$
& \\
\hline

II) & Additive generalized twisted Gabidulin codes
\newline\cite{sheekey2016new,otal2016additive,lunardon2018generalized}
& $\begin{gathered}
(Q^{nk},p^{(un,h)},p^{(un,ujk-h)},
Q,p^{(u,h)})\\[2pt]
d=n-k+1
\end{gathered}$
& $\eta\neq0$ \\
\hline

III) & Multi-twisted Gabidulin codes 
\newline\cite{puchinger2017further,li2026lambda,li2027twists}
& $\begin{gathered}
(Q^{nk},Q^n,\ast,Q,Q)\\[2pt]
d=n-k+1
\end{gathered}$
& \\
\hline

IV) & Trombetti--Zhou codes
\newline\cite{trombetti2018new}
& $\begin{gathered}
(Q^{nk},Q^{n/2},Q^{n/2},Q,Q)\\[2pt]
d=n-k+1
\end{gathered}$
& $n$ even, $Q$ odd \\
\hline

V) & Csajb\'ok--Marino--Polverino--Zhou codes and duals
\newline\cite{csajbok2020mrd}
& $\begin{gathered}
(Q^{nk},Q^n,Q^n,Q,Q)\\[2pt]
d=n-k+1
\end{gathered}$
& $n=7$, $Q$ odd, $k\in\{3,4\}$; or $n=8$,
$Q\equiv1\pmod3$, $k\in\{3,5\}$ \\
\hline

VI) & Codes from scattered polynomials
\newline\cite{longobardi2025scattered} and references therein
& $\begin{gathered}
(Q^{2n},Q^n,\ast,Q,Q)\\[2pt]
d=n-1
\end{gathered}$
& $k=2$ \\
\hline

VII) & $S_k(\eta,\rho,G)$, $\eta\neq0$
\newline\cite[Theorem~9]{sheekey2020new};
\cite[Theorem~5.18]{gomez2025adjoint}
& $\begin{gathered}
(Q^{nk},p^{(an,h)},p^{(an,ajtk-h)},
Q,p^{(a,h)})\\[2pt]
d=n-k+1
\end{gathered}$
& $at=u$ \\
\hline

VIII) & $S_k(0,\id,G)$
\newline\cite[Theorem~9]{sheekey2020new};
\cite[Theorem~5.18]{gomez2025adjoint}
& $\begin{gathered}
(Q^{nk},p^{an},p^{an},Q,p^a)\\[2pt]
d=n-k+1
\end{gathered}$
& $at=u$ \\
\hline

IX) & $D_k(\gamma,G)$
\newline\cite[Theorems~6.1--6.2]{lobillo2025quotients};
\cite[Theorem~5.19]{gomez2025adjoint}
& $\begin{gathered}
(Q^{nk},p^{an/2},p^{an/2},Q,p^a)\\[2pt]
d=n-k+1
\end{gathered}$
& $at=u$, $n$ even, $p$ odd
 \\
\hline
\end{tabularx}

\caption{Nuclear parameters of the MRD codes considered in
$M_n(\F_Q)$.}
\label{tab:HK-comparison}
\label{tab:parameters}
\end{table}
Row III) concerns the $\F_{Q^n}$-linear multi-twisted
constructions: each added coefficient is an
$\F_{Q^n}$-linear function of the free coefficients in the
polynomial model. Only their square MRD instances are
considered. The left idealiser contains the field
of scalar multiplication maps on $\F_{Q^n}$. These codes are $\F_Q$-linear, so their left idealiser
is a finite field by
\cite[Corollary~5.6]{lunardon2018nuclei}.
Since this field acts on $\F_Q^n$, its order is at most
$Q^n$. Therefore its order is exactly $Q^n$.

We now return to our construction. Let $q_0=p^e$, $q=q_0^2$,
let $n\geq5$ be odd, and let $2\leq k\leq n-2$.
We use the fields
\[
\K_0=\F_{q_0},\qquad
\LL'=\F_{q_0^n},\qquad
\LL=\F_{q^n},
\]
and write $R=\LL[X;\sigma]$, where $\sigma$ generates
$\Gal(\LL/\fq)$, as in our construction.
Let $F(Y)\in\fq[Y]$ be monic and irreducible of degree
$s\geq1$, with $F(0)\neq0$, and put
$\EF=\fq[Y]/(F(Y))$. Assume that
$\gamma\in\LL^\times$ satisfies
\begin{equation}\label{eq:HK-newness-norm}
F(0)^k\N_{\LL/\fq}(\gamma)\notin\K_0.
\end{equation}
By \Cref{th:HK-MRD,th:HK-parameters}, the code
$\C=\HH_k(\gamma,F)$ lies in $M_n(\EF)$, has minimum
distance $n-k+1$, and has nuclear parameters
\begin{equation}\label{eq:HK-newness-parameters}
\nu(\C)=\bigl(q^{nsk},q_0^n,q_0^n,q^s,q_0\bigr).
\end{equation}
Thus the table applies with
\[
Q=q^s=p^{2es},
\qquad
u=2es.
\]

We regard $\fq$ as the subfield of $\EF$ of order $q$.
For an additive code $\mathcal V\subseteq M_n(\EF)$, let
$\langle\mathcal V\rangle_{\fq}$ be the smallest
$\fq$-linear subspace of $M_n(\EF)$ containing $\mathcal V$,
and define
\[
r_q(\mathcal V)
:=\dim_{\fq}\langle\mathcal V\rangle_{\fq}.
\]
Here the scalar action is the usual scalar multiplication
of matrices over $\EF$.

\begin{lemma}\label{lem:HK-quadratic-span}
Let $n\geq3$ be odd,
$s\geq1$, and $1\leq k<n$. The following hold.
\begin{enumerate}[label=(\roman*)]
\item
If $\mathcal V,\mathcal V'\subseteq M_n(\EF)$ are
equivalent additive codes, then
$r_q(\mathcal V)=r_q(\mathcal V')$.
Moreover, $r_q(\mathcal V^{\top})=r_q(\mathcal V)$.

\item
For every $\gamma\in\LL^\times$, we have $
r_q\bigl(\HH_k(\gamma,F)\bigr)=n(sk+1)$.

\item
Let $S_k(0,\id,G)$ be the code constructed
over $\LL'[Z;\tau]$, where $\tau$ generates
$\Gal(\LL'/\K_0)$ and $G(Y)\in\K_0[Y]$ is monic
and irreducible of degree $2s$.
Since $q_0^{2s}=q^s$, this code can be represented in
$M_n(\EF)$, and
\[
r_q\bigl(S_k(0,\id,G)\bigr)
=n\min\{2sk,ns\}.
\]
\end{enumerate}
\end{lemma}

\begin{proof}
For (i), write $\mathcal V'=U\mathcal V^\alpha W$, where
$U,W\in\GL_n(\EF)$ and $\alpha\in\Aut(\EF)$.
Since every automorphism of $\EF$ preserves its unique
subfield of order $q$, we have $\alpha(\fq)=\fq$.
Therefore
\[
\langle\mathcal V'\rangle_{\fq}
=U\bigl(\langle\mathcal V\rangle_{\fq}\bigr)^\alpha W.
\]
The map $A\mapsto UA^\alpha W$ is bijective and
$\fq$-semilinear, and hence preserves $\fq$-dimension.
Similarly,
\[
\langle\mathcal V^{\top}\rangle_{\fq}
=\bigl(\langle\mathcal V\rangle_{\fq}\bigr)^{\top}.
\]

For (ii), choose $\omega\in\fq\setminus\K_0$.
Since $n$ is odd, $\LL'\cap\fq=\K_0$, so
$\omega\notin\LL'$.
As $[\LL:\LL']=2$, the elements $1,\omega$ form a
basis of $\LL$ over $\LL'$. Consequently,
\[
\operatorname{span}_{\fq}(\LL')=\LL,
\qquad
\operatorname{span}_{\fq}(\gamma\LL')=\LL.
\]
In the definition of $\HH_k(\gamma,F)$, the constant
coefficient ranges over $\LL'$, the coefficient of $X^{sk}$
ranges independently over $\gamma\LL'$, and all intermediate
coefficients range independently over $\LL$. Thus
\[
\left\langle\HH_k(\gamma,F)\right\rangle_{\fq}
=\left\{
\sum_{i=0}^{sk}a_iX^i+RF(X^n):a_i\in\LL
\right\}.
\]
Since $sk<ns=\deg F(X^n)$, distinct polynomials of degree
at most $sk$ represent distinct elements of $R/RF(X^n)$. This proves (ii).

For (iii), put
\[
R_0=\LL'[Z;\tau],
\qquad
A_G=R_0/R_0G(Z^n).
\]
Since $n$ is odd, restriction to $\LL'$ induces an isomorphism
\[
\Gal(\LL/\fq)\longrightarrow\Gal(\LL'/\K_0).
\]
Thus $\tau$ extends uniquely to an automorphism
$\widetilde\tau$ of $\LL$ fixing $\fq$.
This extension has order $n$.
Put
\[
R_1=\LL[Z;\widetilde\tau].
\]
The inclusion $\LL'\subseteq\LL$ then identifies $R_0$
with a subring of $R_1$.

Since $G$ is irreducible of degree $2s$ over $\K_0$
and $[\fq:\K_0]=2$, it factors over $\fq$ as the product
of two monic irreducible polynomials of degree $s$.
Choose one such factor $H(Y)\in\fq[Y]$, and put
\[
A_H=R_1/R_1H(Z^n).
\]
In particular, $H(0)\neq0$.
Since $H(Y)$ divides $G(Y)$, the inclusion
$R_0\subseteq R_1$ induces a unital homomorphism
\[
\psi:A_G\longrightarrow A_H,
\qquad
a+R_0G(Z^n)\longmapsto a+R_1H(Z^n).
\]
The algebra $A_G$ is simple, so $\psi$ is injective.
Moreover,
\[
|A_G|
=(q_0^n)^{2ns}
=q^{n^2s}
=(q^n)^{ns}
=|A_H|.
\]
Consequently, $\psi$ is an isomorphism.

Choose an $\fq$-algebra isomorphism
\[
\fq[Y]/(H(Y))\cong\EF.
\]
Using this identification of the centre, the construction
in \eqref{eq:artin} gives an $\fq$-algebra isomorphism
\[
A_H\cong M_n(\EF).
\]
Together with $\psi$, this provides a matrix realization
of $A_G$ in which the scalar action of $\fq$ agrees with
the one used to define $r_q$.

Under these identifications, the code $S_k(0,\id,G)$
is represented in $A_H$ by
\[
\left\{
\sum_{i=0}^{2sk-1}a_iZ^i+R_1H(Z^n):
a_i\in\LL'
\right\}.
\]
As shown in (ii),
we get $
\operatorname{span}_{\fq}(\LL')=\LL$.
Therefore, computing the span in $A_H$, we obtain
\[
\left\langle S_k(0,\id,G)\right\rangle_{\fq}
=
\left\{
\sum_{i=0}^{2sk-1}a_iZ^i+R_1H(Z^n):
a_i\in\LL
\right\}.
\]

Since $\deg H(Z^n)=ns$, every class in $A_H$ has
a unique representative of degree less than $ns$.
If $2sk\leq ns$, the coefficients in the preceding
display are independent, and the displayed space has
dimension
\[
2sk[\LL:\fq]=2nsk
\]
over $\fq$.
If $2sk>ns$, the displayed space contains every
representative of degree less than $ns$ and hence
equals $A_H$, whose dimension over $\fq$ is $n^2s$.
Thus
\[
r_q\bigl(S_k(0,\id,G)\bigr)
=n\min\{2sk,ns\},
\]
as required.
\end{proof}

\begin{remark}
For the codes $S_k(\eta,\rho,G)$ with $\eta\neq0$
and $2\leq k\leq n-2$, the orders of the left and
right idealisers are
\[
p^{\gcd(an,h)}
\qquad\text{and}\qquad
p^{\gcd(an,ajtk-h)},
\]
respectively.
For $k\leq n/2$, these follow from the fixed fields
$\Fix(\rho)$ and $\Fix(\sigma^{tk}\rho^{-1})$ in
\cite[Theorem~9]{sheekey2020new}, since
$\sigma(z)=z^{p^{aj}}$ and $\rho(z)=z^{p^h}$.
For $k>n/2$, the duality formula in
\cite[Proposition~5.9]{gomez2025adjoint},
together with \Cref{lem:HK-idealisers-duality} and
\[
\gcd(an,ajt(n-k)+h)=\gcd(an,ajtk-h),
\]
gives the same orders.
\end{remark}
\begin{theorem}\label{th:HK-newness}
The family $\HH_k(\gamma,F)$ contains new MRD codes
for all odd $n\geq5$, all $s\geq1$, and all
$2\leq k\leq n-2$ such that $n\nmid sk$.
\end{theorem}

\begin{proof}
Put
\[
\C=\HH_k(\gamma,F),
\qquad
Q=q^s=p^{2es}.
\]
By \Cref{prop:idequiv}, equivalence preserves the orders of
the two idealisers, whereas by
\Cref{lem:HK-idealisers-duality} the adjoint operation exchanges their
orders and Delsarte duality preserves them. By
\eqref{eq:HK-newness-parameters}, both idealisers of $\C$
have order
\[
q_0^n=p^{en}.
\]

We consider the families in Table~\ref{tab:HK-comparison}.

\begin{enumerate}
\item
Every code in family I), III), V), or VI) has at least one
idealiser of order
\[
Q^n=p^{2esn}>p^{en}.
\]
The same remains true, possibly after exchanging the two
idealisers, for its adjoint, its Delsarte dual, and the
adjoint of its Delsarte dual. Hence none of these codes can
be equivalent to $\C$.

\item
Families IV) and IX) require $n$ to be even. Since the
matrix size is preserved by equivalence, adjunction and
Delsarte duality, they cannot yield a code equivalent to
$\C$, because $n$ is odd.

\item
Consider a code from family VII), presented over
$\F_{p^a}$ with defining polynomial of degree $t$, where
\[
at=2es.
\]
Write
\[
\rho(z)=z^{p^h},
\qquad
\sigma(z)=z^{p^{aj}},
\qquad
\gcd(j,n)=1,
\]
and denote the dimension parameter of the code that we are comparing by $k'$. If that code or its adjoint is equivalent
to $\C$, equality of cardinalities gives $k'=k$.
If its Delsarte dual or the adjoint of its Delsarte dual
is equivalent to $\C$, then
\[
Q^{n(n-k')}=|\C|=Q^{nk},
\]
so $k'=n-k$.
In either case, both idealisers of the original code must
have order $p^{en}$. Thus
\[
\gcd(an,h)=
\gcd(an,ajtk'-h)=en.
\]
It follows that $en\mid ajtk'=2esjk'$, and therefore
$n\mid sk'$, since $n$ is odd and $\gcd(j,n)=1$.
For both possible values $k'\in\{k,n-k\}$, this implies
$n\mid sk$, contrary to the hypothesis.

Family II) is the specialization
\[
a=2es,\qquad t=1,\qquad G(Y)=Y-1,
\]
and is therefore excluded by the same argument.

\item
It remains to consider family VIII).
A code from this family, or any of its adjoints or Delsarte
duals, can be equivalent to $\C$ only if
\[
p^{an}=p^{en}.
\]
Thus $a=e$ and, since $at=2es$, we obtain $t=2s$.
The coefficient field is therefore $\LL'$, and the defining
polynomial $G(Y)\in\K_0[Y]$ has degree $2s$.

Consider first a member of this family with the same
cardinality as $\C$. Its dimension parameter must be $k$,
so it has the form $S_k(0,\id,G)$.
Since $2\leq k\leq n-2$ and $s\geq1$, we have
\[
sk+1<2sk
\qquad\text{and}\qquad
sk+1<ns.
\]
Consequently, \Cref{lem:HK-quadratic-span} gives
\[
r_q(\C)
=n(sk+1)
<n\min\{2sk,ns\}
=r_q\bigl(S_k(0,\id,G)\bigr).
\]
The invariance of $r_q$ under equivalence and transposition
therefore excludes both this code and its adjoint.

Finally, if the Delsarte dual of a member of family VIII)
has the same cardinality as $\C$, that member must have
dimension parameter $n-k$.
By \cite[Proposition~5.9]{gomez2025adjoint}, its dual is
equivalent to
\[
S_k(0,\id,\widehat G),
\]
where $\widehat G$ is the monic reciprocal of $G$.
Since $\widehat G$ is again irreducible of degree $2s$
over $\K_0$, the same span comparison excludes this dual.
The invariance of $r_q$ under transposition also excludes
its adjoint.
\end{enumerate}

This proves the assertion.
\end{proof}

\subsection{Comparison with known semifields}
\label{ssec:HK-semifield-comparison}

Throughout this subsection, let $q_0=p^e$, let $n\geq3$
be odd, and let $s\geq2$. Denote by $\mathfrak H_{n,s}(q_0)$
the family of semifields $\A_{\gamma,f}$ constructed in
\Cref{th:HK-explicit-semifield}, as $F$, $\gamma$ and $f$
vary subject to its hypotheses. Their left multiplication
spread sets are equivalent to $\HH_1(\gamma,F)$, and
\Cref{cor:HK-semifield-nuclei} gives
\begin{equation}\label{eq:HK-semifield-comparison-parameters}
\nu(\A_{\gamma,f})
=\bigl(q_0^{2ns},q_0^n,q_0^n,q_0^{2s},q_0\bigr).
\end{equation}

We
first exclude several classes of semifields using these parameters.
The dimensions over the three nuclei are $2s,2s,n$,
all greater than two. Thus our semifields are not isotopic
to any semifield two-dimensional over a nucleus.
Moreover, all three nuclei have order greater than the
centre. Since a commutative semifield $\A$ satisfies
$\cN_\ell(\A)=\cN_r(\A)=Z(\A)$, see e.g. \cite{marino2012nuclei}, this also excludes isotopy to
commutative semifields. In particular, it
excludes the Zhou--Pott semifields
\cite{zhou2013twoparameter} and the
G\"olo\u glu--K\"olsch semifields
\cite{gologlu2023exponential}.
Finally, $n$ is odd, so $n\neq2s$ and exactly two of
our nucleus orders are equal. Hence semifields whose
three nuclei have equal order are excluded as well.

These exclusions also apply to the corresponding Knuth
orbits: Knuth operations permute the three nucleus orders
and preserve the order of the centre
\cite{knuth1965finite}. In the comparisons below, we
therefore allow every permutation of the three nucleus
orders.

Table~\ref{tab:HK-semifield-comparison} lists the further
families considered below and their nuclear parameters,
in the order fixed in \eqref{eq:semifield-nuclear-parameters}.
For background on these constructions, we refer to
\cite{lavrauw2011finite,kantor2006finite} and
\cite[Sections~2.6 and~5.2]{sheekey2020new}.
The parameters in each row are subject to the existence
conditions in the cited construction. In the rows involving
$S_1(\eta,\rho,G)$ and $D_1(\gamma,G)$, the coefficient
field is $\F_{p^{ar}}$, the automorphism is
$\sigma(z)=z^{p^{aj}}$, with $\gcd(j,r)=1$, and $G$
has degree $t$ over $\F_{p^a}$. Here $r\geq3$ and
$t\geq2$; the cases $r=1$ yield fields, and those with
$r=2$ are two-dimensional over a nucleus.
Finally, for $S_1(\eta,\rho,G)$, write $\rho(z)=z^{p^h}$. For $\eta=0$, the construction is independent of $\rho$.
In particular, $S_1(0,\rho,G)=S_1(0,\id,G)$ represents the
left multiplication spread set of a cyclic semifield
\cite[Sections~3.3 and~4]{sheekey2020new}.

\begin{table}[!htbp]
\centering
\footnotesize
\setlength{\tabcolsep}{4pt}
\renewcommand{\arraystretch}{1.35}
\begin{tabular}{|>{\raggedright\arraybackslash}p{.26\textwidth}|
>{\centering\arraybackslash}p{.46\textwidth}|
>{\raggedright\arraybackslash}p{.20\textwidth}|}
\hline
\textbf{Family} & \textbf{Nuclear parameters} & \textbf{Reference} \\
\hline
$\mathfrak H_{n,s}(q_0)$
& $(q_0^{2ns},q_0^n,q_0^n,q_0^{2s},q_0)$
& \Cref{cor:HK-semifield-nuclei} \\
\hline\hline
Generalized twisted fields
& $
(p^v,p^{(v,b)},p^{(v,c-b)},p^{(v,c)},p^{(v,b,c)})
$
& \cite[Section~2.6]{sheekey2020new} \\
\hline
$S_1(\eta,\rho,G)$, $\eta\neq0$
& $
(p^{art},p^{(ar,h)},p^{(ar,ajt-h)},p^{at},p^{(a,h)})
$
& \cite[Corollary~1]{sheekey2020new} \\
\hline
$S_1(0,\id,G)$
& $(p^{art},p^{ar},p^{ar},p^{at},p^a)$
& \cite[Corollary~1]{sheekey2020new} \\
\hline
$D_1(\gamma,G)$
\newline($p$ odd, $r$ even)
& $(p^{art},p^{ar/2},p^{ar/2},p^{at},p^a)$
& \cite[Corollary~6.5]{lobillo2025quotients} \\
\hline
K\"olsch semifields $\mathbb S_{\sigma,\tau,\alpha,\eta}$
& $
(p^{2m},p^{(m,b,c)},p^{(m,2b)},p^{(m,b,c)},\ast)
$
& \cite[Theorem~6.14]{kolsch2024unifying} \\
\hline
\end{tabular}
\caption{Nuclear parameters of the semifields used in the
comparison. 
In the last row,
$\sigma(z)=z^{p^b}$ and $\tau(z)=z^{p^c}$ on
$\F_{p^m}$; $\ast$ denotes a centre order not needed
for the comparison.}
\label{tab:HK-semifield-comparison}
\end{table}

\begin{proposition}\label{prop:HK-semifield-newness}
Suppose that $n\nmid s$. Then no member of
$\mathfrak H_{n,s}(q_0)$ is isotopic to a semifield in
any of the other rows of
Table~\ref{tab:HK-semifield-comparison}, or to a member
of its Knuth orbit. Consequently, the family of semifields $\mathfrak H_{n,s}(q_0)$ contains new isotopy classes of semifields for an infinite set of parameters. 
\end{proposition}

\begin{proof}
Let $\A=\A_{\gamma,f}\in\mathfrak H_{n,s}(q_0)$.
Suppose, for a contradiction, that $\A$ is isotopic
to a semifield $\mathbb B'$ in the Knuth orbit of
a semifield $\mathbb B$ belonging to one of the
other rows of
Table~\ref{tab:HK-semifield-comparison}.

By \eqref{eq:HK-semifield-comparison-parameters},
\[
\nu(\A)
=
\bigl(
p^{2ens},p^{en},p^{en},p^{2es},p^e
\bigr).
\]
Since $n$ is odd, $en\neq2es$.
Isotopy preserves the nuclear parameters, whereas
Knuth operations preserve the orders of the semifield
and its centre and permute the three nucleus orders.
Consequently,
\[
|\mathbb B|=p^{2ens},
\qquad
|Z(\mathbb B)|=p^e,
\]
and exactly two nuclei of $\mathbb B$ have order
$p^{en}$, while the remaining nucleus has order
$p^{2es}$.

Suppose first that $\mathbb B$ is a generalized
twisted field.
The greatest common divisor of any two of the integers
\[
\gcd(v,b),\qquad
\gcd(v,c-b),\qquad
\gcd(v,c)
\]
is $\gcd(v,b,c)$.
Since two of these integers must equal $en$, it follows
that $\gcd(v,b,c)=en$.
Thus $|Z(\mathbb B)|=p^{en}$, contrary to
$|Z(\mathbb B)|=p^e$, since $n\geq3$.

Suppose next that $\mathbb B$ has spread set
$S_1(\eta,\rho,G)$, with $\eta\neq0$.
Use the parameters $a,r,t,h,j$ specified above, and put
\[
u_1=\gcd(ar,h),
\qquad
u_2=\gcd(ar,ajt-h).
\]
Equality of the semifield orders gives
\[
art=2ens.
\]
Moreover, the three integers $u_1,u_2,at$ consist
of two occurrences of $en$ and one occurrence of $2es$.
In particular, either $at=2es$ or $at=en$.

If $at=2es$, then $r=n$ and $u_1=u_2=en$.
Hence $en$ divides both $h$ and $ajt-h$, and therefore
\[
en\mid ajt=2esj.
\]
It follows that $n\mid2sj$.
Since $n$ is odd and $\gcd(j,n)=1$, we have
$\gcd(n,2j)=1$, so $n\mid s$, a contradiction.

If $at=en$, then $ajt=enj$, and one of $u_1,u_2$
equals $en$, while the other equals $2es$.
The equality $u_1=en$ implies $en\mid ar$ and
$en\mid h$.
The equality $u_2=en$ implies $en\mid ar$ and
$en\mid enj-h$, and hence again $en\mid h$.
Thus, in either case,
\[
en\mid ar,\qquad
en\mid h,\qquad
en\mid enj-h.
\]
Consequently, $en$ divides both
$\gcd(ar,h)=u_1$ and $\gcd(ar,enj-h)=u_2$.
Since one of these integers equals $2es$, we obtain
$en\mid2es$.
The oddness of $n$ now gives $n\mid s$, again a
contradiction.

Suppose that $\mathbb B$ is a cyclic 
semifield with spread set $S_1(0,\id,G)$.
Its nuclear parameters are
\[
\nu(\mathbb B)
=
\bigl(p^{art},p^{ar},p^{ar},p^{at},p^a\bigr).
\]
Equality of the centre orders gives $a=e$.
Since exactly two nucleus orders of $\mathbb B$
must equal $p^{en}$, and the third must equal
$p^{2es}$, we also have
\[
ar=en,\qquad at=2es.
\]
Therefore $r=n$ and $t=2s$.
In particular, the coefficient field of this
construction can be identified with
$\LL'=\F_{q_0^n}$, and
$G(Y)\in\K_0[Y]$ is monic and irreducible of degree
$2s$.

The right nucleus of $\mathbb B$ is its unique nucleus
of order $p^{2es}$.
The same is true of $\A$, and hence of $\mathbb B'$.
Therefore the Knuth permutation taking $\mathbb B$
to $\mathbb B'$ must fix the position of the right
nucleus.
The only possibilities are the identity permutation
and the transposition of the left and middle nuclei.

Identify the full right nuclei of $\A$, $\mathbb B$
and $\mathbb B'$ with
$\EF\cong\F_{q_0^{2s}}$, and represent their left
multiplication spread sets in $M_n(\EF)$.
With this convention, the Knuth operation represented
by matrix transposition interchanges the left and
middle nuclei: transposition exchanges the two
idealisers, which correspond to these nuclei by
\eqref{eq:nuclei-spread-invariants}.
Thus the left multiplication spread set of
$\mathbb B'$ is equivalent to either
\[
S_1(0,\id,G)
\qquad\text{or}\qquad
S_1(0,\id,G)^\top.
\]
The left multiplication spread set of $\A$ is
equivalent to $\HH_1(\gamma,F)$.
By \cite[Proposition~3]{sheekey2020new}, the assumed
isotopy between $\A$ and $\mathbb B'$ therefore implies
that
\[
\HH_1(\gamma,F)\sim S_1(0,\id,G)
\qquad\text{or}\qquad
\HH_1(\gamma,F)\sim S_1(0,\id,G)^\top.
\]

By \Cref{lem:HK-quadratic-span},
\[
r_q\bigl(\HH_1(\gamma,F)\bigr)=n(s+1),
\]
whereas
\[
\begin{aligned}
r_q\bigl(S_1(0,\id,G)^\top\bigr)
&=r_q\bigl(S_1(0,\id,G)\bigr)\\
&=n\min\{2s,ns\}\\
&=2ns,
\end{aligned}
\]
since $n\geq3$.
As $s\geq2$, we have $n(s+1)<2ns$.
This contradicts the invariance of $r_q$ under
equivalence, and excludes both possibilities.

Suppose now that $\mathbb B$ has spread set
$D_1(\gamma',G)$.
By \cite[Corollary~6.5]{lobillo2025quotients},
\[
\nu(\mathbb B)
=
\bigl(p^{art},p^{ar/2},p^{ar/2},p^{at},p^a\bigr).
\]
The centre order and the two equal nucleus orders
therefore give
\[
a=e,\qquad \frac{ar}{2}=en,\qquad at=2es.
\]
It follows that $r=2n$ and $t=2s$, and hence
\[
|\mathbb B|=p^{art}=p^{4ens},
\]
contrary to $|\mathbb B|=p^{2ens}$.

Finally, suppose that
$\mathbb B=\mathbb S_{\sigma,\tau,\alpha,\eta}$
belongs to the last row of the table.
By \cite[Theorem~6.14]{kolsch2024unifying},
its left and right nuclei have order
$p^{\gcd(m,b,c)}$, and its middle nucleus has order
$p^{\gcd(m,2b)}$.
Since precisely two of its nucleus orders must
equal $p^{en}$, we obtain
\[
\gcd(m,b,c)=en,
\qquad
\gcd(m,2b)=2es.
\]
However,
\[
\gcd(m,b,c)\mid\gcd(m,2b),
\]
so $en\mid2es$.
Since $n$ is odd, this implies $n\mid s$,
a contradiction.

For completeness, the cases $t=1$ omitted from the
corresponding rows of the table are also excluded.
For $S_1(\eta,\rho,G)$ with $\eta\neq0$, these are
generalized twisted fields, already considered above.
For $S_1(0,\id,G)$, they are fields.
For $D_1(\gamma',G)$, they are semifields
two-dimensional over a nucleus.
The latter two possibilities, together with their
Knuth orbits, are excluded because the dimensions
of $\A$ over its three nuclei are $2s,2s,n$,
all strictly greater than two.

\end{proof}
Note that the smallest admissible choice in
\Cref{prop:HK-semifield-newness} is $n=3$ and $s=2$,
giving nuclear parameters
\[
\bigl(q_0^{12},q_0^3,q_0^3,q_0^4,q_0\bigr).
\]
These coincide with the parameters of cyclic
semifields represented by $S_1(0,\id,G)$, with
coefficient field $\F_{q_0^3}$ and $G$ irreducible of
degree four over $\F_{q_0}$.
Nevertheless, the corresponding spread sets have
$\F_{q_0^2}$-span dimensions $9$ and $12$, respectively,
and are therefore inequivalent.

\section{The linearised polynomial framework}
\label{sec:HK-linearized}

Linearised polynomials provide a standard representation
of rank-metric codes as sets of linear endomorphisms:
polynomial composition corresponds to multiplication
in the endomorphism algebra, and the dimension of the
root space determines the rank; see
\cite{sheekey2016new,sheekeysurvey}.
We
reformulate our construction in this language.
Specifically, we specialize to $F(Y)=Y-1$ and state
the resulting properties concerning the MRD condition,
duality, idealisers and inequivalence.
These statements follow from the results established
in the preceding sections and make explicit the
connection with the polynomial descriptions of
known families.

Let $q_0=p^e$, $q=q_0^2$, and let $n\geq3$ be odd.
Retain the notation
\[
\LL=\F_{q^n},\qquad
\LL'=\F_{q_0^n},\qquad
\K_0=\F_{q_0}.
\]
Let $\sigma$ be a generator of $\Gal(\LL/\fq)$.
Write
\[
\cL_{n,\sigma}
=
\left\{
\sum_{i=0}^{n-1}a_ix^{\sigma^i}:a_i\in\LL
\right\},
\]
where $x^{\sigma^i}$ denotes $\sigma^i(x)$.
We regard these expressions as $\fq$-linear
endomorphisms of $\LL$, with composition determined by
\[
(ax^{\sigma^i})\circ(bx^{\sigma^j})
=
a\sigma^i(b)x^{\sigma^{i+j}},
\]
where powers of $\sigma$ are read modulo $n$.
The correspondence
\[
\sum_{i=0}^{n-1}a_iX^i+R(X^n-1)
\longmapsto
\sum_{i=0}^{n-1}a_ix^{\sigma^i}
\]
is an $\fq$-algebra isomorphism from
$R/R(X^n-1)$ onto $\cL_{n,\sigma}$.

For $\gamma\in\LL^\times$ and $1\leq k<n$,
the specialization of our construction is therefore
\begin{equation}\label{eq:HK-linearized-family}
\HH_k(\gamma,Y-1)
=
\left\{
ax+\sum_{i=1}^{k-1}c_ix^{\sigma^i}
+\gamma bx^{\sigma^k}:
a,b\in\LL',\ c_i\in\LL
\right\}.
\end{equation}

\begin{proposition}
    \label{cor:HK-linearized-MRD}
Suppose that $\N_{\LL/\fq}(\gamma)\notin\K_0$.
For every $1\leq k<n$, the code
$\HH_k(\gamma,Y-1)$ is a $\K_0$-linear MRD code in $\cL_{n,\sigma}\cong M_n(\F_q)$,
with cardinality $q^{nk}$ and minimum rank
distance $n-k+1$.
\end{proposition}

\begin{proof}
Apply \Cref{th:HK-MRD} with $F(Y)=Y-1$.
Since $F(0)=-1\in\K_0^\times$, its norm condition
is equivalent to the assumed one.
\end{proof}

For $A(x)=\sum_{i=0}^{n-1}a_ix^{\sigma^i}$,
the adjoint is represented by
\[
A^\top(x)
=
\sum_{i=0}^{n-1}\sigma^{-i}(a_i)x^{\sigma^{-i}}.
\]
For additive codes, Delsarte duality is represented
by orthogonality with respect to
\[
\langle A,B\rangle
=
\Tr_{\LL/\F_p}
\left(\sum_{i=0}^{n-1}a_ib_i\right),
\qquad
B(x)=\sum_{i=0}^{n-1}b_ix^{\sigma^i}.
\]
Thus $\C^\top=\{A^\top:A\in\C\}$ and
$\C^\perp$ is the orthogonal complement of $\C$
with respect to this form, see \cite{sheekey2016new}.
These operations agree, up to equivalence, with
the corresponding matrix operations.

\begin{proposition}\label{prop:HK-linearized-duality}
For every $\gamma\in\LL^\times$ and $1\leq k<n$,
\[
\HH_k(\gamma,Y-1)^\perp
\sim\HH_{n-k}(\gamma,Y-1),
\qquad
\HH_k(\gamma,Y-1)^\top
\sim\HH_k(\gamma^{-1},Y-1).
\]
\end{proposition}

\begin{proof}
Apply \Cref{th:HK-adjoint-dual}, noting that
$\widehat{Y-1}=Y-1$ and
$\HH_{n-k}(-\gamma,Y-1)=\HH_{n-k}(\gamma,Y-1)$.
\end{proof}

When $k=1$, the code consists of the polynomials
$ax+\gamma bx^\sigma$, with $a,b\in\LL'$.
Under the norm condition,
$\LL=\LL'\oplus\gamma\LL'$, and the multiplication
\[
(a+\gamma b)\star z=az+\gamma b\sigma(z)
\]
defines the opposite Hughes--Kleinfeld semifield
of \Cref{prop:HK-field-realization}.

\begin{proposition}\label{prop:HK-linearized-idealisers}
Let $\gamma\in\LL^\times$, let $1\leq k<n$, and put
$\C=\HH_k(\gamma,Y-1)$.
The idealisers of $\C$ in $\cL_{n,\sigma}$ are
\[
\lid(\C)=\rid(\C)=\{ax:a\in\LL'\}.
\]
If $2\leq k<n$ and
$\N_{\LL/\fq}(\gamma)\notin\K_0$, then also
\[
\Cen(\C)=\{ax:a\in\fq\},
\qquad
Z(\C)=\{ax:a\in\K_0\}.
\]
\end{proposition}

\begin{proof}
These are the specializations of
\Cref{prop:HK-idealisers,th:HK-parameters}
to $F(Y)=Y-1$, for which $\EF=\fq$.
\end{proof}

\begin{corollary}\label{cor:HK-linearized-newness}
Suppose that $n\geq5$ odd, $2\leq k\leq n-2$, and
$\N_{\LL/\fq}(\gamma)\notin\K_0$.
Then $\HH_k(\gamma,Y-1)$ is not equivalent to
any code from the families listed in
Table~\ref{tab:HK-comparison}, nor to any of their
adjoints, Delsarte duals, or adjoints of Delsarte duals.
\end{corollary}

\begin{proof}
Apply \Cref{th:HK-newness} with $s=1$,
observing that $n\nmid k$.
\end{proof}

\section*{Declaration of AI use}
We developed the mathematical ideas in this paper independently of
generative AI. While revising the manuscript, we used ChatGPT to help clarify notation, improve grammar and identify typographical errors.
Each author has checked the mathematical arguments and takes full
responsibility for the content of the paper.

\section*{Acknowledgments}

This work was supported by the Italian National Group for Algebraic and Geometric Structures and
their Applications (GNSAGA–INdAM); by the
Galileo 2026 Programme of the Italo-French
University (project \emph{New Trends in Contemporary
Coding Theory}, grant nos.~G26-260 and 54322VM);
and by the University of Naples Federico II through
its International Agreements Funding Programme
(2026--2028, Research Action Line B,
DR/2025/3606), within the framework of the
bilateral cooperation agreement with
Universit\'e de Rennes (IRMAR).

\bibliographystyle{abbrv}
\bibliography{biblio}

@article{albert1961generalized,
	AUTHOR = {Albert, A. A.},
	TITLE = {Generalized twisted fields},
	JOURNAL = {Pacific Journal of Mathematics},
	VOLUME = {11},
	YEAR = {1961},
	PAGES = {1--8},
	ISSN = {0030-8730,1945-5844},
	MRCLASS = {17.10 (12.99)},
	MRNUMBER = {122850},
	MRREVIEWER = {L.\ A.\ Kokoris},
	URL = {http://projecteuclid.org/euclid.pjm/1103037530},
}

@article{neriSantonastaso2026skew,
  author = {Neri, Alessandro and Santonastaso, Paolo},
  title = {Skew polynomial representations of matrix algebras
    and applications to coding theory},
  journal = {Journal of the London Mathematical Society},
  volume = {114},
  number = {5},
  pages = {e70755},
  year = {2026},
  doi = {10.1112/jlms.70755}
}

@article{albert1942non,
  author = {Albert, A. Adrian},
  title = {Non-associative algebras. I. Fundamental concepts and isotopy},
  journal = {Annals of Mathematics},
  volume = {43},
  number = {4},
  pages = {685--707},
  year = {1942},
  doi = {10.2307/1968960}
}

@article{gologlu2023exponential,
	author  = {Faruk G{\"o}lo{\u g}lu and Lukas K{\"o}lsch},
	title   = {An exponential bound on the number of non-isotopic commutative semifields},
	journal = {Transactions of the American Mathematical Society},
	volume  = {376},
	number  = {3},
	pages   = {1683--1716},
	year    = {2023},
	doi     = {10.1090/tran/8785}
}

@article{csajbok2020mrd,
	title={{MRD} codes with maximum idealizers},
	author={Csajb{\'o}k, Bence and Marino, Giuseppe and Polverino, Olga and Zhou, Yue},
	journal={Discrete Mathematics},
	volume={343},
	number={9},
	pages={111985},
	year={2020},
	publisher={Elsevier}
}

@article{de2015algebraic,
	title={Algebraic structures of MRD codes},
	author={de la Cruz, Javier and Kiermaier, Michael and Wassermann, Alfred and Willems, Wolfgang},
	journal = {Advances in Mathematics of Communications},
	volume = {10},
	number = {3},
	pages = {499-510},
	year = {2016}
}

@article{coulter2008commutative,
	title={Commutative presemifields and semifields},
	author={Coulter, Robert S. and Henderson, Marie},
	journal={Advances in Mathematics},
	volume={217},
	number={1},
	pages={282--304},
	year={2008}
}

@article{zhou2013twoparameter,
	title={A new family of semifields with 2 parameters},
	author={Zhou, Yue and Pott, Alexander},
	journal={Advances in Mathematics},
	volume={234},
	pages={43--60},
	year={2013}
}

@article {Jha1989analog,
	AUTHOR = {Jha, V. and Johnson, N. L.},
	TITLE = {An analog of the {A}lbert-{K}nuth theorem on the orders of
	finite semifields, and a complete solution to {C}ofman's
	subplane problem},
	JOURNAL = {Algebras Groups Geom.},
	FJOURNAL = {Algebras, Groups and Geometries},
	VOLUME = {6},
	YEAR = {1989},
	NUMBER = {1},
	PAGES = {1--35},
	ISSN = {0741-9937},
	MRCLASS = {51E15 (05B25 17A35 51A40)},
	MRNUMBER = {1023461},
	MRREVIEWER = {T.\ G.\ Ostrom},
}

@article {delsarte1978bilinear,
	AUTHOR = {Delsarte, Philippe},
	TITLE = {Bilinear forms over a finite field, with applications to
	coding theory},
	JOURNAL = {Journal of Combinatorial Theory, Series A},
	VOLUME = {25},
	YEAR = {1978},
	NUMBER = {3},
	PAGES = "226--241",
	ISSN = {0097-3165},
	CODEN = {JCBTA7},
	MRCLASS = {94B99 (94B25)},
	MRREVIEWER = {F. J. MacWilliams},
	DOI = {10.1016/0097-3165(78)90015-8},
	URL = {http://dx.doi.org/10.1016/0097-3165(78)90015-8},
}

@article{dickson1906commutative,
	title={On commutative linear algebras in which division is always uniquely possible},
	author={Dickson, Leonard Eugene},
	journal={Transactions of the American Mathematical Society},
	volume={7},
	number={4},
	pages={514--522},
	year={1906}
}

@article{gabidulin1985theory,
	title={Theory of codes with maximum rank distance},
	author={Gabidulin, Ernest Mukhamedovich},
	journal={Problemy peredachi informatsii},
	volume={21},
	number={1},
	pages={3--16},
	year={1985},
	publisher={Russian Academy of Sciences, Branch of Informatics, Computer Equipment and~…}
}

@article{longobardi2024standard,
  author  = {Longobardi, Giovanni and Zanella, Corrado},
  title   = {A standard form for scattered linearized polynomials
             and properties of the related translation planes},
  journal = {Journal of Algebraic Combinatorics},
  year    = {2024},
  volume  = {59},
  number  = {4},
  pages   = {917--937},
  doi     = {10.1007/s10801-024-01317-y}
}

@article{kolsch2026iterative,
  title={Iterative constructions of semifields 2-dimensional over a nucleus},
  author={K{\"o}lsch, Lukas and Santonastaso, Paolo and Zhou, Yue},
  journal={arXiv preprint arXiv:2611.25182},
  year={2026}
}

@article{hughes1960seminuclear,
	author = {D. R. Hughes and Erwin Kleinfeld},
	journal = {American Journal of Mathematics},
	number = {3},
	pages = {389--392},
	publisher = {Johns Hopkins University Press},
	title = {Seminuclear Extensions of {Galois} Fields},
	urldate = {2023-11-05},
	volume = {82},
	year = {1960}
}

@article{Gabidulins,
	title={The new construction of rank codes},
	author={Kshevetskiy, Alexander and Gabidulin, Ernst},
	journal={Proceedings. International Symposium on Information Theory, 2005},
	volume={},
	number={},
	pages={2105--2108},
	year={2005},
	publisher={Springer}
}

@article{gomez2019computing,
	AUTHOR = {G\'omez-Torrecillas, Jos\'e{} and Lobillo, F. J. and Navarro,
	Gabriel},
	TITLE = {Computing the bound of an {O}re polynomial. {A}pplications to
	factorization},
	JOURNAL = {Journal of Symbolic Computation},
	VOLUME = {92},
	YEAR = {2019},
	PAGES = {269--297},
	ISSN = {0747-7171,1095-855X},
	MRCLASS = {16S36 (16Z05 68W30)},
	MRNUMBER = {3907357},
	MRREVIEWER = {Alireza\ Nasr-Isfahani},
	DOI = {10.1016/j.jsc.2018.04.018},
	URL = {https://doi.org/10.1016/j.jsc.2018.04.018},
}

@book{jacobson2009finite,
	title={Finite-dimensional division algebras over fields},
	author={Jacobson, Nathan},
	year={2009},
	publisher={Springer Science \& Business Media}
}

@article{kantor2004symplectic,
	title={Symplectic semifield planes and $\mathbb{Z}_4$--linear codes},
	author={Kantor, William and Williams, Michael},
	journal={Transactions of the American Mathematical Society},
	volume={356},
	number={3},
	pages={895--938},
	year={2004}
}

@incollection {kantor2006finite,
	AUTHOR = {Kantor, William M.},
	TITLE = {Finite semifields},
	BOOKTITLE = {Finite geometries, groups, and computation},
	PAGES = {103--114},
	PUBLISHER = {Walter de Gruyter, Berlin},
	YEAR = {2006},
	ISBN = {978-3-11-018220-0; 3-11-018220-3},
	MRCLASS = {51A40 (12K10 17A35)},
	MRNUMBER = {2258004},
}

@article{kantor_commutative_2003,
	title = "Commutative semifields and symplectic spreads",
	journal = "Journal of Algebra",
	volume = "270",
	number = "1",
	pages = "96{\textendash}114",
	year = "2003",
	note = "",
	issn = "0021-8693",
	doi = "DOI: 10.1016/S0021-8693(03)00411-3",
	url = "http://www.sciencedirect.com/science/article/B6WH2-49CKWR4-1/2/2820c7865bcee663a4c6879627fcce04",
	author = "William M. Kantor"
}

@article{knuth1965finite,
	title={Finite semifields and projective planes},
	author={Knuth, Donald E},
	journal={Journal of Algebra},
	volume={2},
	number={2},
	pages={182--217},
	year={1965},
	publisher={Elsevier}
}

@article{lavrauw2011finite,
	title={Finite semifields},
	author={Lavrauw, Michel and Polverino, Olga},
	journal={Current research topics in Galois Geometry},
	pages={131--160},
	year={2011},
	publisher={NOVA Academic Publishers New York}
}

@article{lunardon2018generalized,
	title={Generalized twisted {G}abidulin codes},
	author={Lunardon, Guglielmo and Trombetti, Rocco and Zhou, Yue},
	journal={Journal of Combinatorial Theory, Series A},
	volume={159},
	pages={79--106},
	year={2018},
	publisher={Elsevier}
}

@article{lunardon2018nuclei,
	title={On kernels and nuclei of rank metric codes},
	author={Lunardon, Guglielmo and Trombetti, Rocco and Zhou, Yue},
	journal={Journal of Algebraic Combinatorics},
	volume={46},
	pages={313--340},
	year={2017}
}

@article{marino2012nuclei,
	title={On the nuclei of a finite semifield},
	author={Marino, Giuseppe and Polverino, Olga},
	journal={Theory and applications of finite fields},
	volume={Contemporary Mathematics, 579},
	pages={123--141},
	year={2012}
}

@ARTICLE{Martinez2018skew,
	author={Mart{\'\i}nez-Pe{\~n}as, U.},
	title={Skew and linearized {R}eed–{S}olomon codes and maximum sum rank distance codes over any division ring},
	journal={Journal of Algebra},
	year={2018},
	volume={504},
	pages={587-612},
	doi={10.1016/j.jalgebra.2018.02.005},
	document_type={Article},
	source={Scopus},
}

@article{neri2021twisted,
	title={Twisted linearized {R}eed-{S}olomon codes: A skew polynomial framework},
	author={Neri, Alessandro},
	journal={Journal of Algebra},
	volume={609},
	pages={792--839},
	year={2022},
	publisher={Elsevier}
}

@article{ore1933theory,
	author = {Oystein Ore},
	journal = {Annals of Mathematics},
	number = {3},
	pages = {480--508},
	publisher = {Annals of Mathematics},
	title = {Theory of Non-Commutative Polynomials},
	volume = {34},
	year = {1933}
}

@article{otal2016additive,
	title={Additive rank metric codes},
	author={Otal, Kamil and {\"O}zbudak, Ferruh},
	journal={IEEE Transactions on Information Theory},
	volume={63},
	number={1},
	pages={164--168},
	year={2016},
	publisher={IEEE}
}

@article{petit1966certains,
	title={Sur certains quasi-corps g{\'e}n{\'e}ralisant un type d'anneau-quotient},
	author={Petit, Jean-Claude},
	journal={S{\'e}minaire Dubreil. Alg{\`e}bre et th{\'e}orie des nombres},
	volume={20},
	number={2},
	pages={1--18},
	year={1966}
}

@article{thompson2023division,
  author  = {Thompson, Daniel and Pumpl{\"u}n, Susanne},
  title   = {Division algebras and {MRD} codes from skew polynomials},
  journal = {Glasgow Mathematical Journal},
  volume  = {65},
  number  = {2},
  pages   = {480--500},
  year    = {2023},
  doi     = {10.1017/S001708952300006X}
}

@article{trombetti2018new,
	title={A New Family of {MRD} Codes in {$\mathbb F_{q}^{2n\times 2n}$} With Right and Middle Nuclei {$\mathbb F_{q^n}$}},
	author={Trombetti, Rocco and Zhou, Yue},
	journal={IEEE Transactions on Information Theory},
	volume={65},
	number={2},
	pages={1054--1062},
	year={2018},
	publisher={IEEE}
}

@article{sheekey2016new,
	title={A new family of linear maximum rank distance codes},
	author={Sheekey, John},
	journal={Advances in Mathematics of Communications},
	volume={10},
	number={3},
	pages={475},
	year={2016},
	publisher={American Institute of Mathematical Sciences}
}

@article{sheekeysurvey,
	title={{MRD} codes: constructions and connections},
	author={Sheekey, John},
	journal={Combinatorics and Finite Fields: Difference Sets, Polynomials, Pseudorandomness and Applications},
	volume={23},
	number={},
	pages={},
	year={2019},
	publisher={Walter de Gruyter GmbH & Co KG}
}

@article{sheekey2020new,
	title={New semifields and new {MRD} codes from skew polynomial rings},
	author={Sheekey, John},
	journal={Journal of the London Mathematical Society},
	volume={101},
	number={1},
	pages={432--456},
	year={2020},
	publisher={Wiley Online Library}
}

@article{gomez2025adjoint,
	title={Adjoint and duality for rank-metric codes in a skew polynomial framework},
	author={G{\'o}mez-Torrecillas, Jos{\'e} and Lobillo, Francisco Javier and Navarro, Gabriel and Santonastaso, Paolo},
	journal={arXiv preprint 	arXiv:2511.05084},
	year={2025}
}

@article{lobillo2025quotients,
	  author  = {Lobillo, F. J. and Santonastaso, Paolo and Sheekey, John},
  title   = {Quotients of skew polynomial rings: New constructions of division algebras and {MRD} codes},
  journal = {Journal of Algebra},
  volume  = {691},
  pages   = {648--693},
  year    = {2026},
  doi     = {10.1016/j.jalgebra.2025.11.024}
}

@book{goodearl2004introduction,
	title={An introduction to noncommutative Noetherian rings},
	author={Goodearl, Kenneth R and Warfield, Robert B},
	year={2004},
	publisher={Cambridge university press}
}

@article{santonastaso2026autotopism,
  title={On the autotopism groups and the equivalence of finite cyclic semifields},
  author={Santonastaso, Paolo and Zhou, Yue},
  journal={arXiv preprint arXiv:2607.19172},
  year={2026}
}

@inproceedings{gomez2014basic,
  title={Basic module theory over non-commutative rings with computational aspects of operator algebras},
  author={G{\'o}mez-Torrecillas, Jos{\'e}},
  booktitle={Algebraic and Algorithmic Aspects of Differential and Integral Operators: 5th International Meeting, AADIOS 2012, Held at the Applications of Computer Algebra Conference, ACA 2012, Sofia, Bulgaria, June 25-28, 2012, Selected and Invited Papers 5},
  pages={23--82},
  year={2014},
  organization={Springer}
}

@book{gille2006central,
  author    = {Gille, Philippe and Szamuely, Tam{\'a}s},
  title     = {Central Simple Algebras and {Galois} Cohomology},
  series    = {Cambridge Studies in Advanced Mathematics},
  volume    = {101},
  publisher = {Cambridge University Press},
  address   = {Cambridge},
  year      = {2006},
  doi       = {10.1017/CBO9780511607219}
}

@article{kolsch2024unifying,
  author = {K{\"o}lsch, Lukas},
  title = {A unifying construction of semifields of order {$p^{2m}$}},
  journal = {arXiv preprint arXiv:2405.09068},
  year = {2024},
  doi = {10.48550/arXiv.2405.09068},
  url = {https://arxiv.org/abs/2405.09068}
}

@inproceedings{puchinger2017further,
  author = {Puchinger, Sven and Rosenkilde, Johan and Sheekey, John},
  title = {Further Generalisations of Twisted {Gabidulin} Codes},
  booktitle = {International Workshop on Coding and Cryptography (WCC)},
  year = {2017},
  url = {https://arxiv.org/abs/1703.08093}
}

@article{li2027twists,
  author = {Li, Ran and Fu, Fang-Wei and Fang, Weijun},
  title = {On twisted {Gabidulin} codes with {$\ell$} twists},
  journal = {Advances in Mathematics of Communications},
  volume = {27},
  pages = {101086},
  year = {2027},
  note = {Published online 17 September 2026},
  doi = {10.3934/amc.2026.101086},
  url = {https://www.aimsciences.org/article/doi/10.3934/amc.2026.101086}
}

@article{pumpluen2026skew,
  author = {Pumpl{\"u}n, Susanne},
  title = {A skew polynomial framework for constructing division algebras
           and linear maximum rank distance codes},
  journal = {arXiv preprint arXiv:2606.18371},
  year = {2026},
  doi = {10.48550/arXiv.2606.18371},
  url = {https://arxiv.org/abs/2606.18371}
}

@article{li2026lambda,
  author  = {Li, Ran and Zhang, Jun and Fu, Fang-Wei},
  title   = {On Twisted {Gabidulin} Codes and
             {$\boldsymbol{\lambda}$}-Twisted {Gabidulin} Codes},
  journal = {IEEE Transactions on Communications},
  volume  = {74},
  pages   = {12531--12543},
  year    = {2026},
  doi     = {10.1109/TCOMM.2026.3720920}
}

@article{longobardi2025scattered,
  author  = {Longobardi, Giovanni},
  title   = {Scattered polynomials: an overview on their properties, connections and applications},
  journal = {The Art of Discrete and Applied Mathematics},
  volume  = {9},
  number  = {2},
  year    = {2026},
  doi     = {10.26493/2590-9770.1842.2f0}
}
\end{document}